\documentclass[]{abi_template}

\usepackage[toc,page,header]{appendix}
\usepackage{amsmath}
\usepackage{amssymb}
\usepackage{graphicx}
\usepackage{booktabs}
\usepackage{tabularx}
\usepackage{array}
\usepackage{cleveref}
\usepackage{lmodern}
\usepackage{fix-cm}

\crefname{table}{Table}{Tables}
\crefname{figure}{Figure}{Figures}

\newcommand{\corpus}{DualHCAb-138M}
\newcommand{\plm}{VHHlex}
\newcommand{\genmodel}{VHHCast}
\newcommand{\bench}{VHHCompass}

\newcommand{\best}[1]{{\bfseries #1}}
\newcommand{\second}[1]{\uline{#1}}

\title{Sequence-Native Foundation Models for Single-Domain Antibody Representation and Design}

\author{AbIntelli Bio Research Team}
\date{\today}

\abstract{
Single-domain antibodies combine compact molecular architectures with remarkable functional diversity, yet the principles governing the development of foundation models for these molecules remain poorly understood. In particular, how biological repertoire diversity, model scale, and domain specialization contribute to transferable representations remains an open question.
Here, we investigate these questions through a sequence-native framework spanning repertoire construction, representation learning, systematic evaluation, and antigen-conditioned generation. We assemble \corpus{}, a collection of approximately 138 million unique single-domain antibody sequences integrating public camelid VHHs with proprietary immunized fully human heavy-chain-only antibodies. At matched sampling depth, introducing a second biological repertoire yields 1.38--1.57 times as many newly discovered CDR3 sequence clusters as continued sampling within a single repertoire.
Using this corpus, we develop \plm{}, a family of 300M, 600M, and 6B parameter encoders alongside a retrieval-augmented 600M variant (\plm-RAR-600M), and evaluate their representations on \bench{}, a unified benchmark of 20 tasks. All three single-sequence \plm{} models outperform all 14 public baselines, with domain specialization improving performance in 50 of 60 matched model--task comparisons while only six tasks improve monotonically with increasing model size. Adding repertoire retrieval (\plm-RAR-600M) further reaches the top aggregate rank among all 18 evaluated encoders. On 2,445 experimentally characterized \emph{de novo} designs, \plm-6B improves retrospective candidate ranking over its general-purpose initialization on 14 of 17 held-out targets.
We further examine the role of sequence representations in computational antibody design through fixed-framework CDR redesign and \genmodel{}, an antigen-conditioned full-length VHH generator. Across these settings, we observe improvements in predicted structural confidence and demonstrate full-length generation without requiring a predefined antibody framework or user-supplied antigen structure.
Together, our findings establish repertoire diversity, domain specialization, and endpoint-dependent model scale as complementary considerations in developing foundation models for single-domain antibody engineering.
}

\begin{document}
\normalem
\maketitle

\begingroup
\setlength{\parskip}{2pt}
\section{Introduction}
\label{sec:intro}

Single-domain variable regions of camelid heavy-chain-only antibodies (VHHs, or nanobodies) recognize antigens autonomously without a light chain~\citep{hamers1993heavy}. Their compact size, high solubility, and extended complementarity-determining region~3 (CDR3) loops enable straightforward production and access to recessed epitopes inaccessible to conventional IgGs. Developing VHH therapeutics, however, requires both discovering binders for new targets and optimizing candidates across properties such as affinity, stability, developability, and humanization, since even modest framework mutations can reshape CDR3 conformation~\citep{kinoshita2022framework}. These properties make single-domain antibodies a particularly informative setting for studying biological sequence representations. Within a single variable domain, a relatively conserved structural architecture must accommodate substantial sequence diversity while supporting a wide range of molecular and functional properties. This raises a broader question for antibody foundation modeling: To what extent can representations learned from large-scale immune repertoires capture information that transfers across distinct biological backgrounds, experimental assays, and engineering objectives?

In practical VHH discovery and engineering, experimental structures are costly to obtain, so available data consist overwhelmingly of amino-acid sequences. Yet many leading methods across both representation learning and generative design rely on explicit 3D structures. On the representation side, structure-aware and multimodal protein models such as GearNet~\citep{zhang2023gearnet}, SaProt~\citep{su2024saprot}, and ESM3~\citep{hayes2025esm3} incorporate explicit 3D atomic coordinates or structural tokens derived from folded structures. On the generative side, structure-based diffusion and co-design pipelines, including RFdiffusion, RFantibody, BoltzGen, RFD4-Proteina, DiffAb, IgGM, and AbX~\citep{watson2023rfdiffusion,bennett2025rfantibody,stark2025boltzgen,corley2026rfd4proteina,luo2022diffab,wang2025iggm,zhu2024abx}, operate in explicit 3D coordinate space and typically fix a VHH framework to redesign only the CDR loops. 
A central distinction in antibody modeling concerns the role that structural information plays in the modeling process. While three-dimensional structures provide valuable information about molecular interactions, experimentally determined structures remain available for only a small fraction of the sequence diversity observed in immune repertoires.
Sequence-native modeling offers a complementary starting point. By treating amino-acid sequences as the primary representation, it enables learning directly from the much broader diversity of experimentally observed repertoires while retaining the flexibility to incorporate structural information where appropriate.
Throughout this work, we use the term sequence-native to describe models that operate directly on amino-acid sequences and do not require user-provided three-dimensional coordinates as their primary input. This formulation remains compatible with structure-informed representations and downstream structural evaluation.
On the representation side, general protein language models (ProtBert, ESM-2, and ESM Cambrian~\citep{rives2021biological,lin2023esm2,elnaggar2022prottrans,esmc2024}) and antibody encoders (AbLang~\citep{olsen2022ablang}, AntiBERTy~\citep{ruffolo2021antiberty}, AntiBERTa2~\citep{barton2024antiberta2}, IgBert~\citep{kenlay2024paired}, nanoBERT~\citep{hadsund2024nanobert}, and VHHBERT~\citep{tsuruta2024vhhbert}), alongside dedicated developability predictors~\citep{harvey2022polyreactivity,valdes2023nbthermo,ramon2025nanomelt}, learn directly from sequence corpora. On the generative side, autoregressive models such as ProGen3~\citep{bhatnagar2025progen3} model full-length sequence distributions directly without explicit 3D coordinate diffusion.

In this work, we follow this sequence-native paradigm to build an integrated foundation-model framework for single-domain antibody representation and design. Because natural camelid VHH repertoires heavily reuse a few V and J alleles and exhibit large clonal expansions~\citep{li2016repertoires,olsen2024germline}, models trained primarily on camelid sequences inherit a skewed view of framework--CDR3 space and assign poor likelihood to the human heavy-chain frameworks required for clinical humanization. To overcome this bias, we construct \corpus{}, a dual-repertoire corpus integrating curated public Camelid VHHs with proprietary immunized fully human HCAbs from ImmuMab Heavy\textsuperscript{\textregistered}~\citep{li2025immumab}, a transgenic mouse platform expressing autonomous human single-domain antibodies~\citep{teng2020vh,nona2026hcab}. On the representation side, existing public VHH benchmarks~\citep{zhang2025nbbench,chungyoun2026flab2,benchbench2026,fricke2026developability,amini2026developability} span disjoint tasks and suffer from train--test sequence overlap, contradictory binary labels, and scoring discrepancies. We therefore build \bench{}, a unified 20-task benchmark, and train the multi-scale \plm{} family (300M, 600M, and 6B), along with a retrieval-augmented 600M variant (\plm-RAR-600M), on \corpus{} using CDR3-70 cluster-balanced sampling. On the generative side, we develop \genmodel{}, an autoregressive sequence model that pairs a VHH-pretrained backbone with frozen antigen encoders via a cross-attention Antigen Conditioner to generate full-length VHHs directly from the target antigen sequence without fixed framework templates or explicit 3D coordinate diffusion. Our main contributions are summarized below:
\begin{itemize}
  \item \textbf{Dual-repertoire corpus (\corpus{}).} Roughly 138M unique IMGT-numbered single-domain antibodies ($\sim$65M public Camelid VHHs and $\sim$73M proprietary Human HCAbs) with zero exact overlap, 0.23\% shared CDR3-70 clusters, and 1.38--1.57$\times$ higher cluster discovery from cross-source mixing, serving as the shared pretraining foundation for both \plm{} and \genmodel{} (\Cref{sec:data}).
  \item \textbf{Representation models (\plm{}) and benchmark (\bench{}).} On our 20-task \bench{} suite spanning four functional dimensions, \plm-6B, \plm-600M, and \plm-300M outperform all 14 public baselines with complementary strengths across tasks, and adding retrieval augmentation (\plm-RAR-600M) achieves the top overall rank among 18 evaluated models, alongside a compute-matched masking ablation. In differentiable fixed-framework CDR redesign, \plm-600M further outperforms ESM-C 6B as an external sequence prior across all six VHH--antigen pairs (\Cref{sec:models_plm,sec:exp_plm}).
  \item \textbf{Antigen-conditioned generator (\genmodel{}).} Scaling the Antigen Conditioner from 8 to 48 layers (105M to 633M parameters) monotonically improves AlphaFold~3~\citep{abramson2024af3} cluster-macro interface confidence on unseen antigen clusters, and \genmodel{} matches or outperforms leading 3D structure-based CDR-design baselines (\Cref{sec:models_gen,sec:exp_gen}).
\end{itemize}

\endgroup

\section{Pretraining Corpus: \corpus{}}
\label{sec:data}

A central premise of our work is that scaling single-domain antibody models requires diversity across \emph{both} framework scaffolds and CDR3 loop families rather than simply accumulating redundant clones from a single biological lineage. To realize this diversity, we construct \corpus{}, a unified pretraining corpus of approximately 138 million unique mature single-domain antibody variable regions aligned under IMGT unique numbering~\citep{lefranc2003imgt}. It combines two non-overlapping biological arms: roughly 65 million public camelid-dominant VHH domains (\textbf{Camelid VHH}, 99.5\% camelid and 0.5\% synthetic, engineered, or other single-domain constructs) and roughly 73 million proprietary fully human heavy-chain-only antibody variable domains from humanized transgenic mice (\textbf{Human HCAb}). Detailed curation rules, software versions, and per-arm statistical breakdowns are provided in Appendix~\ref{app:data_details}.

\subsection{Proprietary Human HCAb Repertoire}
\label{sec:data_private}
Human heavy-chain-only antibody repertoires offer a distinctive biological setting for studying the sequence diversity of autonomous antibody domains. They combine human antibody germline backgrounds with the requirement for independent variable-domain function in the absence of a paired light chain. This combination provides a complementary perspective on single-domain antibody sequence organization and is particularly relevant to understanding the relationship between framework diversity, repertoire composition, and humanization.
From a representation-learning perspective, these population-scale repertoires let us examine how a shared autonomous antibody architecture accommodates sequence diversity across distinct germline backgrounds. Combining them with camelid VHHs allows us to characterize both the sequence features shared across single-domain antibody repertoires and the diversity associated with their distinct biological origins.

\begin{figure}[!htbp]
  \centering
  \includegraphics[width=\textwidth,height=0.76\textheight,keepaspectratio]{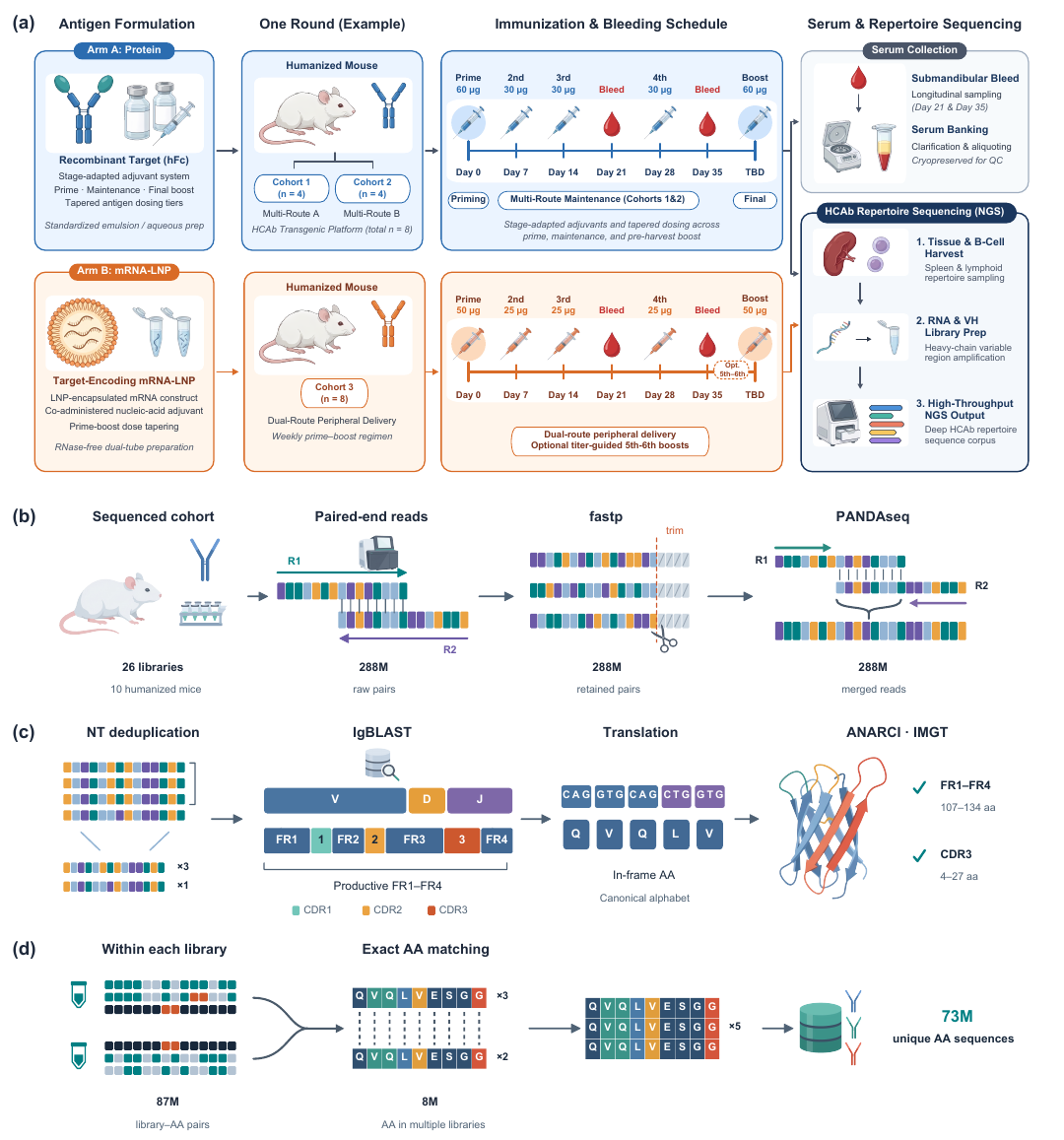}
  \caption{%
    \textbf{Human HCAb immunization, repertoire sequencing, and curation in humanized mice.}
    \textbf{(a)} The two immunization arms, cohort design, sampling schedule, and repertoire sequencing. The cohort sizes in panel~(a) illustrate one round of the standard design.
    \textbf{(b--d)} The sequenced cohort comprised 10 mice and 26 libraries. Counts of raw, retained and merged read pairs all round to 288 million. The 87 million within-library observations represent 73 million unique mature domains after cross-library deduplication.
  }
  \label{fig:immumab_workflow}
\end{figure}

To obtain an antigen-experienced repertoire orthogonal to natural camelid libraries, we generated a proprietary Human HCAb corpus in ImmuMab Heavy\textsuperscript{\textregistered} transgenic mice. These mice are engineered to express fully human heavy-chain-only variable domains using human IGHV, IGHD, and IGHJ genes without paired light chains. Across 9 distinct antigen campaigns, 10 immunized mice, and 26 sequencing libraries, we ran parallel recombinant hFc-fusion protein and target-encoding mRNA-LNP immunization arms with stage-adapted adjuvants and tapered prime--boost regimens (\Cref{fig:immumab_workflow}a). Pairing soluble protein immunization with endogenously expressed mRNA-LNP targets exposed the transgenic human heavy-chain repertoire to diverse native antigen conformations. We then harvested B cells from spleen, lymph nodes, and bone marrow for targeted VH amplification and paired-end sequencing.

High-throughput paired-end sequencing yielded approximately 288M raw read pairs, nearly all of which merged into full-length amplicons via fastp~\citep{chen2018fastp} and PANDAseq~\citep{masella2012pandaseq} (\Cref{fig:immumab_workflow}b). We collapsed identical nucleotides to retain abundance provenance, annotated V(D)J rearrangements with IgBLAST~\citep{ye2013igblast}, translated productive sequences over the 20 canonical amino acids, and assigned IMGT coordinates with ANARCI~\citep{dunbar2016anarci}. This pipeline extracted full-length FR1--FR4 domains spanning 107--134~aa with CDR3 lengths of 4--27~aa (\Cref{fig:immumab_workflow}c). Exact amino-acid deduplication within each library yielded $\sim$87M library--domain pairs, with 11.4\% of unique domains recurring across libraries and accounting for 68.4\% of retained reads. Merging exact matches globally across libraries produced approximately 73 million distinct mature Human HCAb domains (\Cref{fig:immumab_workflow}d; full per-project and germline profiles in Supplementary Figure~\ref{fig:private_hcab_v21}).

Structurally, the proprietary Human HCAb repertoire exhibits distinct biophysical signatures relative to Camelid VHHs. Domains carry a median length of 120~aa (IQR 118--122~aa) and a median CDR3 length of 14~aa (IQR 12--16~aa). Nearly all domains (94.2\%) contain only the canonical intra-domain pair of two cysteines (2-Cys). Four-cysteine (4-Cys) domains account for just 2.1\% and show a +3~aa median CDR3 shift from 14 to 17~aa. Among unambiguous human germline calls, IGHV3-33*01 (14.9\%) and IGHV6-1*01 (13.1\%) lead V-gene usage, while IGHJ4*02 (35.5\%) and IGHJ6*02 (31.5\%) lead J-gene usage. Across the four framework-2 (FR2) hallmark positions (IMGT 42, 49, 50, and 52), human-like VGLW (77.6\%) and IGLW (18.9\%) together account for 96.5\% of complete sequences.

\subsection{Public Camelid VHH Repertoire}
\label{sec:data_public}

In parallel, we collected and standardized publicly available single-domain antibody sequences from public repositories. All sequences were restricted to canonical amino acids, trimmed to mature variable domains under IMGT boundaries (ANARCII/ANARCI~\citep{greenshieldswatson2026anarciu,dunbar2016anarci}), and deduplicated at exact mature-domain resolution. This processing yielded approximately 65 million unique public single-domain sequences (Supplementary Figure~\ref{fig:public_vhh_corpus}).

Camelids account for 99.5\% of unique VHH sequences. Alpacas contribute 43.2\%, llamas 27.6\%, unspecified camelids 21.0\%, and Bactrian camels 7.8\%. Synthetic or engineered constructs account for 0.45\%. Na\"{\i}ve or pre-immune natural repertoires represent 57.9\% of sequences compared with 17.9\% from immunized libraries. CDR1 and CDR2 remain tightly constrained (median 8~aa each), so total domain length (median 124~aa, IQR 120--126~aa) is driven by a broad, right-skewed CDR3 loop (median 17~aa, IQR 13--20~aa). Consistent with canonical camelid structural adaptations, only 51.6\% of public domains carry two cysteines, whereas 27.5\% carry four cysteines and 16.1\% carry three. Stratifying CDR3 length by cysteine count reveals a +4~aa shift in median loop length from 15~aa (2-Cys) to 19~aa (4-Cys and $\ge$5-Cys). For public VHHs, V and J labels denote reference matches inferred from amino-acid alignments, not nucleotide-confirmed alleles. For example, IGHV3-3*01 (34.2\%) and IGHV3S53*01 (29.2\%) represent 63.4\% of alpaca V alignments, and IGHJ4*01 represents 67.2\% of alpaca J alignments. CDR3 length and cysteine content varied across FR2 motifs, including FERG (22.0\%, median CDR3 19~aa, 61.2\% 4-Cys), FERF (13.6\%, 17~aa, 3.3\% 4-Cys), and YQRL (12.9\%, 13~aa, 1.6\% 4-Cys). By contrast, VH-like VGLW accounts for only 5.7\% of Camelid VHH motifs.

\subsection{Complementary Repertoires Expand Sequence Coverage Beyond Within-Source Scaling}
\label{sec:data_integration}

\begin{figure}[!htbp]
  \centering
  \includegraphics[width=\textwidth]{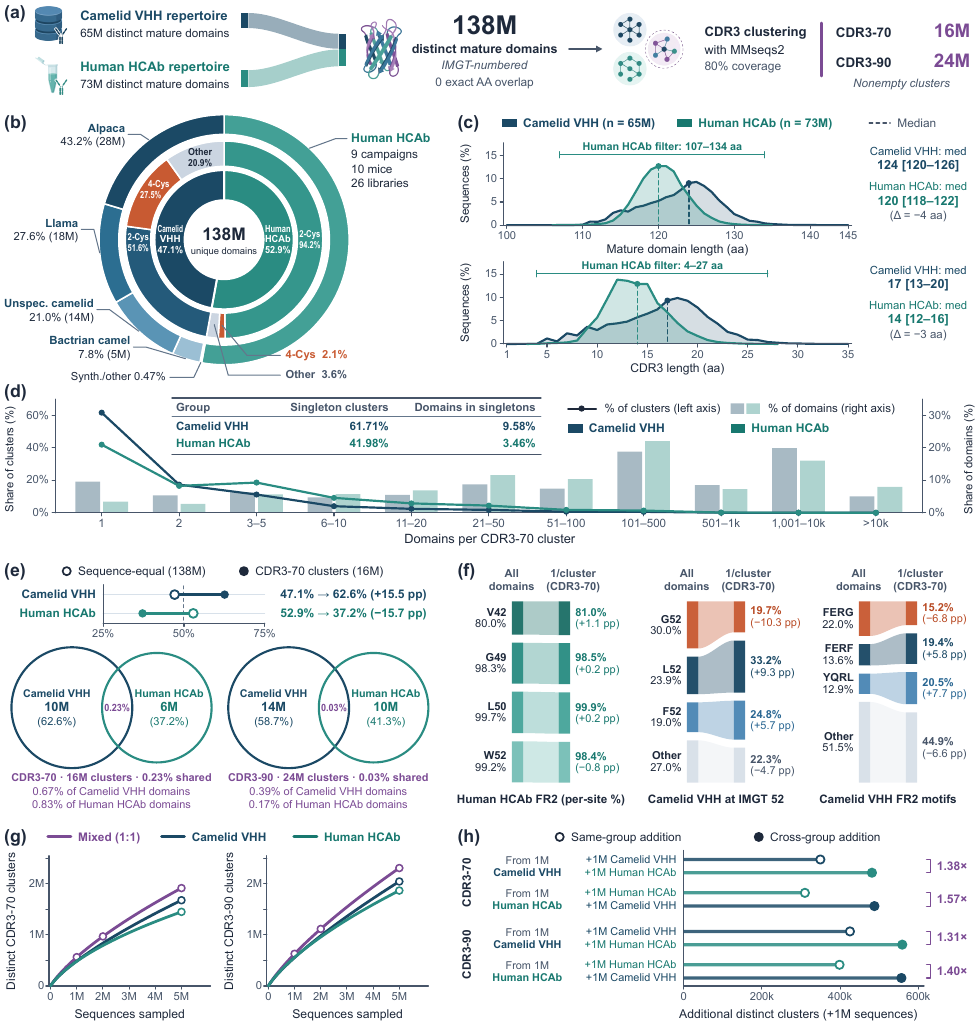}
  \caption{%
    \textbf{Repertoire composition, CDR3 clustering, and sequence coverage in \corpus{}.}
    \textbf{(a)} The Camelid VHH (65M) and Human HCAb (73M) repertoires share no identical mature domains. MMseqs2 groups the 138M domains into 16M CDR3-70 and 24M CDR3-90 clusters. Counts in millions are rounded.
    \textbf{(b)} From inside out, the rings show repertoire shares (47.1\% Camelid VHH, 52.9\% Human HCAb), cysteine counts, and camelid species or the Human HCAb cohort.
    \textbf{(c)} Median lengths for Camelid VHH and Human HCAb are 124 and 120~aa for mature domains (top) and 17 and 14~aa for CDR3 (bottom), respectively.
    \textbf{(d)} CDR3-70 cluster sizes by repertoire. Singletons account for 61.7\% of Camelid VHH clusters and 42.0\% of Human HCAb clusters.
    \textbf{(e)} The Camelid VHH share rises from 47.1\% of sequences to 62.6\% of CDR3-70 clusters. Only 0.23\% of CDR3-70 and 0.03\% of CDR3-90 clusters contain both groups.
    \textbf{(f)} FR2 residue and motif frequencies with equal weight per sequence or per CDR3-70 cluster.
    \textbf{(g)} At equal sampling depths up to 5M domains, a 1:1 mixture covers more clusters at both thresholds than either repertoire alone.
    \textbf{(h)} After sampling 1M domains, the next 1M come from the same repertoire (open circles) or the other repertoire (filled circles). Brackets show the ratio of new cluster counts (other/same).%
  }
  \label{fig:curation_composition}
\end{figure}

Merging the public Camelid VHH arm ($\sim$65M, 47.1\%) and the proprietary Human HCAb arm ($\sim$73M, 52.9\%) forms \corpus{}, totaling approximately 138 million unique IMGT-numbered mature domains with no exact sequence overlap between arms (\Cref{fig:curation_composition}a). The two arms differ in cysteine profiles (94.2\% vs.\ 51.6\% 2-Cys and 2.1\% vs.\ 27.5\% 4-Cys) and CDR3 lengths (median 14 vs.\ 17~aa, \Cref{fig:curation_composition}b--c). Principal component analysis across 55 FR2 and FR3 positions on a balanced 50,000-domain subsample shows clear separation in framework space (Supplementary Figure~\ref{fig:supp_pca_space}). Human HCAb [V/I]GLW sequences split into human IGHV3 and IGHV1/4 clusters, whereas Camelid VHH FERG/YQRL domains occupy a distinct region bridged only sparsely by VH-like G49/L50/W52 variants.

To test whether this separation extends to antigen-binding loops, we jointly clustered all $\sim$138M CDR3 sequences with MMseqs2 Linclust~\citep{steinegger2017mmseqs2,steinegger2018linclust} at 70\% (CDR3-70) and 90\% (CDR3-90) identity and 80\% bidirectional coverage. Clustering produced $\sim$16M CDR3-70 and $\sim$24M CDR3-90 non-empty clusters (\Cref{fig:curation_composition}d--e). Cross-arm family overlap is minimal: only 0.23\% of CDR3-70 clusters and 0.03\% of CDR3-90 clusters contain sequences from both sources. Within each repertoire, 61.7\% of Camelid VHH CDR3-70 clusters and 42.0\% of Human HCAb CDR3-70 clusters contained a single distinct domain (\Cref{fig:curation_composition}d). Switching from sequence-equal to cluster-equal (CDR3-70) weighting reverses the dominant source from Human HCAb (52.9\% of sequences) to Camelid VHH (62.6\% of clusters, \Cref{fig:curation_composition}e). Cluster weighting also rebalances Camelid VHH FR2 motifs, reducing FERG from 22.0\% to 15.2\% while increasing FERF and YQRL, whereas Human HCAb FR2 frequencies shift by less than 1.1 percentage points (\Cref{fig:curation_composition}f).
An important consequence of this observation is that the effective composition of an immune repertoire depends on its sampling distribution. In \corpus{}, the dominant repertoire source changes when moving from sequence-equal to cluster-equal weighting, accompanied by substantial shifts in the relative frequencies of several camelid framework motifs. Thus, two training distributions constructed from exactly the same underlying sequence collection can expose a model to markedly different biological compositions.

The observed separation between the two repertoires raises a broader question about the efficiency of data scaling in immune sequence collections. As sequencing depth increases, recurrent clonal families can lead to diminishing returns in the discovery of distinct sequence clusters. Under a fixed sampling budget, the biological origin of additional sequences may therefore become an important determinant of the marginal diversity recovered.

To quantify this effect, we examine how the expected coverage of distinct CDR3 clusters changes as a function of sampling depth and repertoire composition.
Analytical rarefaction curves show that at a depth of 5M domains, a 1:1 mixture covers more distinct CDR3-70 and CDR3-90 clusters than either repertoire alone (\Cref{fig:curation_composition}g). To quantify the gain, we started with 1M domains from one repertoire and added another 1M domains. Sampling the second million from the other repertoire yielded 1.38--1.57$\times$ as many new CDR3-70 clusters and 1.31--1.40$\times$ as many new CDR3-90 clusters as sampling again from the same repertoire (\Cref{fig:curation_composition}h).

The difference in CDR3 diversity persisted across grouping rules in the frozen release preceding the final public-source filter (Supplementary Figure~\ref{fig:cdr3_sensitivity}). At 70\%, 90\%, and 100\% CDR3 amino-acid identity, a larger fraction of Camelid VHH groups than Human HCAb groups contained a single domain. For samples of five million distinct mature domains per repertoire, we expected 2.26~million unique CDR3 sequences for Camelid VHHs, 13.3\% more than the 2.00~million expected for Human HCAbs. Among 55.04~million Human HCAb domains with V and J allele calls, we held the requirement for identical CDR3 sequences fixed. Requiring matching V and J alleles rather than matching genes increased the number of clonotypes by 9.0\%, from 15.10 to 16.45~million.

Together, these analyses distinguish two complementary dimensions of repertoire scaling. Expanding the biological origins of a corpus determines which regions of sequence space become available, while the sampling distribution determines how frequently different regions contribute to learning.
Across both repertoire directions and two CDR3 clustering resolutions, the biological origin of additional sequences substantially affects their marginal contribution to sequence diversity. These findings motivate evaluating antibody pretraining corpora in terms of the additional biological diversity they provide at a given sampling depth, alongside conventional measures of dataset size.
We next examine how representations learned from this combined repertoire transfer across model scales and downstream biological tasks.
\section{Models and Training}
\label{sec:models}

Building on \corpus{}, we develop two complementary model families for single-domain antibody engineering. \plm{} is a multi-scale masked language model suite for VHH representation learning (\Cref{sec:models_plm}). \genmodel{} is an antigen-conditioned autoregressive generator for \emph{de novo} VHH design (\Cref{sec:models_gen}).

\subsection{VHH Representation Models: \plm{}}
\label{sec:models_plm}

The availability of pretrained protein language models across multiple parameter scales provides an opportunity to examine how domain specialization interacts with model capacity. In particular, it remains unclear whether the advantages of repertoire-specific learning are concentrated in larger models or extend to substantially smaller representations. We therefore study \plm{} across three parameter scales spanning a 20-fold range in model size, with each model initialized from its corresponding general-purpose protein language model.

\paragraph{Backbone and Parameter Scales.}
\plm{} adapts the bidirectional Transformer encoder of ESM Cambrian (ESM-C)~\citep{esmc2024} and initializes from official pretrained weights across three capacity tiers: \plm-300M, \plm-600M, and \plm-6B. Initializing from general protein language models preserves broad evolutionary and folding priors before specializing representations to single-domain antibodies.

\paragraph{Cluster-Balanced Continued Pretraining.}
The relationship between repertoire redundancy and effective data composition observed in (\Cref{sec:data_integration}) motivates explicit consideration of the sampling distribution during continued pretraining. We therefore adopt a cluster-balanced sampling scheme that assigns equal probability to each joint CDR3-70 cluster.
Each sampled cluster contributes one member drawn uniformly at random without downsampling singletons. All models train with masked language modeling (MLM) using fixed amino-acid token budgets per step. \plm-300M is trained for 4,000 steps at 5.12M amino-acid tokens per step (20.48B tokens total), \plm-600M for 2,000 steps at 5.12M tokens per step (10.24B tokens total), and \plm-6B for 2,000 steps at 2.88M tokens per step (5.76B tokens total). Full batching, optimization, and mixed-precision details are provided in Appendix~\ref{app:training_details}.

\paragraph{Masking Objectives.}
Our default pretraining objective applies uniform \textbf{Random 15\%} masking, replacing each valid residue independently with a mask token with probability $0.15$. Because conserved framework sites are easier to reconstruct than hypervariable CDR loops~\citep{olsen2024germline,talaei2026masking}, we additionally evaluate two domain-motivated masking policies at matched 600M scale:
\begin{enumerate}
  \item \textbf{Mixed-Span} (inspired by AbLang-2~\citep{olsen2024germline}): each sequence draws a masking fraction uniformly from $[0.10, 0.40)$ (mean $25\%$). That budget is applied with equal probability ($1/3$ each) as independent random tokens, multiple short spans (3--5 residues separated by at least one visible residue), or a single contiguous long span.
  \item \textbf{CDR3-priority (25\%)}: the per-sequence masking budget stays fixed at $\mathrm{round}(0.15 L)$. Valid CDR3 residues are proposed for masking with elevated probability $0.25$ (capped at the sequence budget), and remaining mask positions are sampled uniformly across non-CDR3 regions.
\end{enumerate}

\paragraph{Retrieval-Augmented Representation (\plm-RAR-600M).}
To incorporate evolutionary context from the full repertoire at encoding time, we develop \plm-RAR-600M by augmenting \plm-600M (575.0M parameters, 36 Transformer layers) with retrieval over \corpus{}. A frozen copy of \plm-600M encodes all $\sim$138M sequences in \corpus{} into L2-normalized last-layer valid-residue mean embeddings. For each query sequence, approximate nearest-neighbor retrieval (IVF with 131,072 inverted lists and HNSW coarse routing) followed by exact cosine rescoring retrieves up to 16 distinct neighbors after excluding exact sequence matches. We insert three query-only residual fusion blocks after Transformer layers 12, 24, and 36 (71.7M additional parameters, totaling 646.7M trainable parameters). Query and retrieved reference sequences pass through the same shared trainable encoder. At each insertion layer, pooled valid reference embeddings modulate query hidden states via zero-initialized AdaRMSNorm-Zero parameters, preserving the initialized \plm-600M outputs at step~0, followed by 18-head QK-RMSNorm cross-attention over per-residue reference hidden states, a SwiGLU feed-forward network (inner width 3,072), and $\tanh$ residual gates. During continued pretraining on 18.72B effective query amino-acid tokens (1.44M query tokens per step under CDR3-70 cluster-uniform sampling, excluding reference tokens and padding), 20\% of queries drop all references via group dropout while the remainder sample up to four distinct references prior to Random 15\% query masking, with MLM cross-entropy computed solely on masked query positions (Appendix~\ref{app:training_details}).

\subsection{Antigen-Conditioned Autoregressive VHH Generation: \genmodel{}}
\label{sec:models_gen}

\begin{figure}[!htbp]
  \centering
  \includegraphics[width=\textwidth]{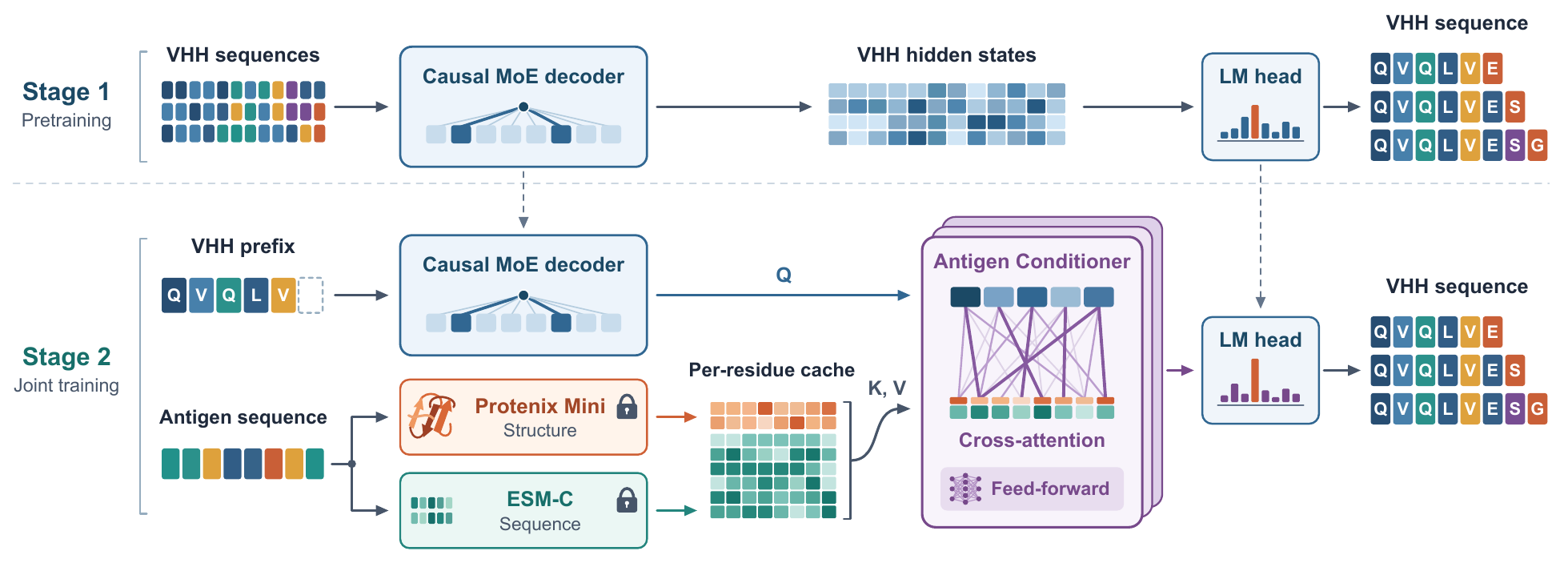}
  \caption{%
    \textbf{Two-stage training of \genmodel{}.}
    Stage~1 pretrains the decoder and language modeling (LM) head on unpaired VHH sequences. Dashed arrows indicate weight transfer to Stage~2, which jointly trains the decoder, Antigen Conditioner, and LM head on antigen--VHH pairs.
    Frozen encoders (locks) represent each of the $M$ antigen residues. Each of the $L$ Antigen Conditioner layers combines VHH queries ($Q$) with antigen keys and values ($K$, $V$). Orange output tiles mark newly predicted residues.%
  }
  \label{fig:gen_arch}
\end{figure}

Representation learning and conditional generation examine complementary aspects of antibody sequence modeling. The former asks whether learned sequence representations retain information relevant to downstream biological properties. The latter asks whether a learned antibody sequence distribution can be conditioned on information about an external molecular context.
We investigate this second question through \genmodel{} (\Cref{fig:gen_arch}), an autoregressive model for antigen-conditioned full-length VHH generation.
This autoregressive encoder--decoder architecture combines a pretrained VHH sequence backbone, frozen structural and evolutionary antigen encoders, and an Antigen Conditioner.

\paragraph{VHH Backbone and Frozen Dual Antigen Encoders.}
For the VHH sequence backbone, we adopt the sparse Mixture-of-Experts (MoE) causal Transformer decoder and language modeling (LM) head architecture of ProGen3-762M~\citep{bhatnagar2025progen3} (8 routed experts with top-2 routing, hidden size $d = 768$, 762.8M parameters), trained from scratch on our single-domain antibody corpus. Given an antigen sequence of length $M$, two complementary frozen encoders extract aligned per-residue representations. Protenix Mini ISM v0.5.0~\citep{bytedance2025protenix} provides structural single-chain per-residue features $\mathbf{S} \in \mathbb{R}^{M \times d_s}$ ($d_s = 768$), while ESM-C 6B~\citep{esmc2024} provides final-layer sequence embeddings $\mathbf{E} \in \mathbb{R}^{M \times d_e}$ ($d_e = 2{,}560$). Concatenating both channels forms a 3,328-dimensional per-residue antigen representation.

\paragraph{Antigen Conditioner.}
To condition VHH generation on the target antigen, we append $L$ residual \emph{Antigen Conditioner} blocks directly after the causal MoE decoder and immediately before the LM head (\Cref{fig:gen_arch}, bottom). Let $\mathbf{H}^{(0)} \in \mathbb{R}^{T \times d}$ ($d = 768$) denote the causal VHH hidden states produced by the decoder for a VHH prefix of length $T$. In each Antigen Conditioner layer $\ell \in \{1, \dots, L\}$, structural and evolutionary antigen channels undergo separate affine-free layer normalization before projection to width $d$:
\begin{equation}
  \mathbf{A}^{(\ell)} = W_p^{(\ell)} \big[\mathrm{LN}(\mathbf{S}) \,\|\, \mathrm{LN}(\mathbf{E})\big] + \mathbf{b}_p^{(\ell)} \in \mathbb{R}^{M \times d}.
\end{equation}
A mask-averaged global antigen vector $\bar{\mathbf{a}}^{(\ell)} \in \mathbb{R}^d$ produces six AdaLN-Zero~\citep{peebles2023dit} modulation parameters $(\boldsymbol{\alpha}_a^{(\ell)}, \boldsymbol{\gamma}_a^{(\ell)}, \mathbf{g}_a^{(\ell)}, \boldsymbol{\alpha}_f^{(\ell)}, \boldsymbol{\gamma}_f^{(\ell)}, \mathbf{g}_f^{(\ell)})$ via $\mathrm{Linear}(\mathrm{SiLU}(\bar{\mathbf{a}}^{(\ell)}))$. Zero-initializing the final linear layer ensures antigen-conditioned training starts identically from the pretrained VHH distribution. Each Antigen Conditioner layer then applies modulated 12-head cross-attention using VHH hidden states as queries ($Q$) over per-residue antigen keys and values ($K$, $V$), followed by a modulated two-layer GELU feed-forward network ($d \to 3{,}072 \to d$):
\begin{align}
  \tilde{\mathbf{H}}^{(\ell)} &= \mathrm{LN}\big(\mathbf{H}^{(\ell-1)}\big) \odot \big(1 + \boldsymbol{\gamma}_a^{(\ell)}\big) + \boldsymbol{\alpha}_a^{(\ell)}, \\
  \mathbf{U}^{(\ell)} &= \mathbf{H}^{(\ell-1)} + \mathbf{g}_a^{(\ell)} \odot \mathrm{CrossAttn}_{12}\big(\tilde{\mathbf{H}}^{(\ell)},\, \mathbf{A}^{(\ell)},\, \mathbf{A}^{(\ell)}\big), \\
  \mathbf{H}^{(\ell)} &= \mathbf{U}^{(\ell)} + \mathbf{g}_f^{(\ell)} \odot \mathrm{FFN}_{3072}\Big(\mathrm{LN}\big(\mathbf{U}^{(\ell)}\big) \odot \big(1 + \boldsymbol{\gamma}_f^{(\ell)}\big) + \boldsymbol{\alpha}_f^{(\ell)}\Big).
\end{align}
Each Antigen Conditioner layer adds 13.18M trainable parameters. To evaluate conditioning capacity scaling, we train a controlled four-tier series: \genmodel-R8 ($L=8$, 105.5M Antigen Conditioner, 868.2M trainable), \genmodel-R16 ($L=16$, 210.9M, 973.7M trainable), \genmodel-R32 ($L=32$, 421.8M, 1.18B trainable), and our flagship model \textbf{\genmodel{} (\genmodel-R48)} ($L=48$, 632.7M Antigen Conditioner, 1.40B trainable).

\paragraph{Stage~1: Unconditional VHH Backbone Pretraining.}
Before antigen conditioning, we pretrain the causal MoE decoder and LM head from scratch for 6,000 steps on single-domain antibody sequences sampled uniformly across CDR3-70 clusters (\Cref{fig:gen_arch}, top). Following ProGen3, two-thirds of training sequences use standard causal language modeling and one-third use autoregressive multi-span infilling. The resulting unconditional VHH prior initializes both the decoder and LM head in Stage~2.

\paragraph{Stage~2: Antigen-Conditioned Joint Training.}
Stage~2 trains on 360,027 equally weighted positive antigen--VHH binding pairs. This set combines 348,188 high-confidence public binding pairs (retaining high-throughput screening observations only when supported by both background and replicate quality-control checks) with 11,839 proprietary repertoire-enriched pairs (filtered at $\ge 0.01\%$ within-sample relative abundance). To prevent target leakage, all antigen sequences (maximum length 2,046~aa) are clustered with MMseqs2 at $\ge 70\%$ identity and $\ge 80\%$ bidirectional coverage via connected components. Partitioning into disjoint antigen clusters yields 753 training clusters, 26 validation clusters (1,097 pairs), and 26 test clusters (1,097 pairs). During joint training (\Cref{fig:gen_arch}, bottom), both antigen encoders remain frozen while the Stage~1-initialized decoder, all $L$ Antigen Conditioner layers, and the LM head train for 20,000 updates under causal next-token cross-entropy over VHH tokens only. Each model selects the single checkpoint achieving minimum validation loss across the 1,097 held-out pairs (selected steps: 700, 2,000, 4,000, and 7,000 for R8, R16, R32, and R48, respectively). Full batching, optimization, and validation details are reported in Appendix~\ref{app:training_details}.

\section{Experiments}
\label{sec:experiments}

We evaluate our single-domain antibody foundation models across two complementary fronts. First, we assess multi-scale representation learning on a unified 20-task benchmark and evaluate \plm{}-guided differentiable fixed-framework CDR redesign (\Cref{sec:exp_plm}). Second, we evaluate antigen-conditioned \emph{de novo} VHH generation via AlphaFold~3 complex co-folding across isolated antigen clusters (\Cref{sec:exp_gen}).

\subsection{VHH Representation Learning}
\label{sec:exp_plm}

\subsubsection{\bench{} Benchmark Construction}
\label{sec:benchmark}

Reliable evaluation of antibody foundation models is complicated by the hierarchical organization of immune repertoires and the heterogeneous origins of experimental measurements. Sequences collected from related clonal families, variants derived from common parental antibodies, and measurements obtained within individual experimental studies can introduce distinct forms of statistical dependence. Consequently, the biological unit of generalization becomes an important consideration when interpreting model performance.

To characterize the extent of these challenges, we conducted a systematic audit of 874,786 raw records across eleven public nanobody prediction tasks. We identified substantial cross-split redundancy, including 23.3\% of the original CDR infilling test records sharing exact inputs and targets with training or validation data, as well as 141 contradictory-label groups across three classification tasks. We additionally identified discrepancies in reference scoring implementations and near-ceiling performance on two classification endpoints.

Motivated by these findings, we developed \textbf{\bench{}}, a unified evaluation framework combining public datasets with newly curated benchmarks. \bench{} organizes 20 primary tasks into four complementary engineering dimensions and incorporates task-specific evaluation protocols reflecting different biological and experimental settings.

\begin{enumerate}
  \item \textbf{Dimension~1: Sequence \& Evolutionary Modeling (3 tasks).} Two zero-shot tasks compute single-site masked negative log-likelihood (NLL $\downarrow$). Natural VHH NLL scores 1,500 held-out camelid VHHs across 3 species and 5 public studies (species-equal weighted), while Human VH FR NLL scores FR1--FR4 across 1,500 human VH sequences from 5 public studies (study-equal weighted). A third supervised task evaluates simultaneous CDR1--3 infilling (CDRInf NLL $\downarrow$) using a 20-class frozen-encoder readout over 2,842 cleaned test domains.
  \item \textbf{Dimension~2: Biophysical Developability \& Stability (6 tasks).} Thermostability ranking is evaluated under sequence-cluster (Thermo-seq $\rho \uparrow$) and melting-temperature stratified (Thermo-tm $\rho \uparrow$) splits~\citep{valdes2023nbthermo,zhang2025nbbench}. External melting-temperature prediction tests 83 held-out VHHs from 47 families ($\ge 90\%$ identity isolation against 535 NanoMelt development sequences~\citep{ramon2025nanomelt}), ranked by Spearman's $\rho \uparrow$ alongside auxiliary regression metrics MAE $\downarrow$ ($^{\circ}\mathrm{C}$), RMSE $\downarrow$ ($^{\circ}\mathrm{C}$), and $R^2 \uparrow$. Expression yield ranking uses leave-one-study-out splits with $\ge 90\%$ family isolation across 9 assay strata (112 domains from 25 studies~\citep{valdes2023nbthermo}, Yield $\rho \uparrow$). Polyreactivity is assessed on both the cleaned binary panel (PolyRx AUROC $\uparrow$) and a family-isolated polyspecificity reagent assay (PSR AP $\uparrow$, 5-fold cross-validation over 1,664 groups from Harvey et~al.~\citep{harvey2022polyreactivity} at $\ge 90\%$ full-length or $\ge 80\%$ CDR3 identity).
  \item \textbf{Dimension~3: Antigen Binding \& Candidate Reranking (6 tasks).} Paratope localization measures residue-level complex-macro AP $\uparrow$ across 240 held-out VHH--antigen complexes~\citep{zhang2025nbbench}. Binary binding classification targets SARS-CoV-2 (AUROC $\uparrow$~\citep{tsuruta2024vhhbert}) and human IL-6 (hIL6 AP $\uparrow$~\citep{zhang2025nbbench}), while quantitative affinity ranking covers sequence-cluster (Affinity-seq $\rho \uparrow$) and score-stratified (Affinity-score $\rho \uparrow$) splits over 12,734 deduplicated records. Retrospective \emph{de novo} binder reranking evaluates 2,445 unique SPR-measured designs (178 binders and 2,267 nonbinders from six design methods across 17 targets~\citep{benchbench2026}) under 17-fold leave-one-target-out cross-validation (De Novo Rerank Macro AP $\uparrow$). Each fold trains a lightweight readout combining a 32-dimensional $\tanh$-projected VHH embedding with a frozen ESM-C 600M antigen embedding on 16 targets (2,301 or 2,304 VHHs) across three seeds (42--44), reporting unweighted Macro AP across all 17 held-out targets.
  \item \textbf{Dimension~4: Humanization Engineering (5 tasks).} Cross-source ranking of humanized VHH variants covers five measured endpoints: dissociation constant ($K_d$, 9 sources), binding potency ($\mathrm{EC}_{50}$, 3 sources), melting temperature ($T_m$, 2 sources), size-exclusion chromatography monomer purity (SEC, 4 sources), and expression yield (Yield, 4 sources). These data span 590 quantitative values across 211 unique sequences from 7 studies and patent disclosures. Nested leave-one-source-out cross-validation further removes any training sequence sharing $\ge 90\%$ identity or known parent--variant lineage with the held-out source, reporting source-macro Spearman's $\rho \uparrow$ within identical assay strata.
\end{enumerate}

\begin{figure}[!htbp]
  \centering
  \includegraphics[width=\textwidth]{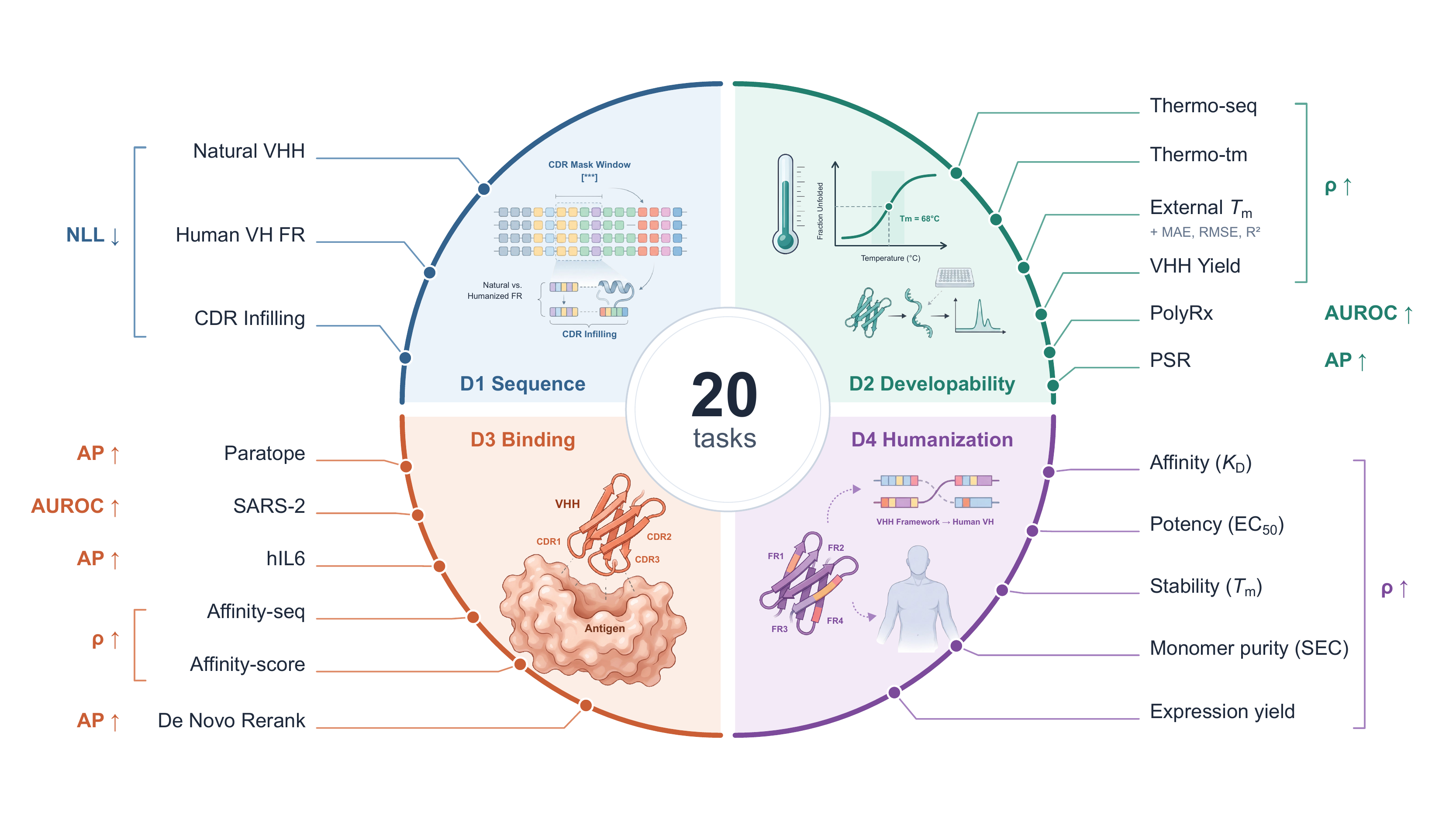}
  \caption{\textbf{Overview of the unified \bench{} benchmark.} The compass organizes 20 primary tasks (with auxiliary MAE, RMSE, and $R^2$ metrics reported alongside Spearman's $\rho$ for External $T_m$) into four engineering dimensions (D1--D4), with outer brackets indicating each task's evaluation metric and optimization direction ($\uparrow$ higher is better, $\downarrow$ lower is better). All endpoints use frozen encoders (readout details in Appendix~\ref{app:eval_protocols}).}
  \label{fig:bench_overview}
\end{figure}

\paragraph{Multiple Levels of Generalization.} Beyond the diversity of prediction objectives, \bench{} evaluates generalization across multiple biological and experimental levels. These include sequence-level prediction, transfer across sequence families, cross-study generalization, retrospective ranking on held-out antigen targets, and evaluation across humanization sources and parental lineages. Each setting captures a different aspect of representation transfer and introduces distinct challenges for model evaluation.
This organization enables us to examine how representation quality varies with both the prediction objective and the level of generalization required by the downstream application.

\paragraph{Leakage Control and Task Filtering.}
Across \bench{}, newly curated developability, reranking, and humanization benchmarks isolate sequence families, targets, or study and lineage sources as detailed above, while the 11 public tasks adopted from NbBench~\citep{zhang2025nbbench} underwent cross-split deduplication, contradictory-label removal, and reference scoring corrections (full curation and audit details in Appendix~\ref{app:eval_protocols}). After cleaning, two NbBench classification tracks, variable-region token classification (VRCls, Macro-F1 0.985--0.999) and single-domain type classification (NbType, Macro-F1 0.976--0.999), saturate across nearly every encoder and offer minimal discriminative signal (Supplementary Table~\ref{tab:app_saturated}). We therefore exclude VRCls and NbType from \bench{}. Together, these cleaning and filtering steps help distinguish genuine representation quality from artifacts introduced by dataset overlap, label inconsistency, and evaluation protocol.

\paragraph{Baselines and Protocol.}
We compare \plm-300M, \plm-600M, \plm-6B, and \plm-RAR-600M against 14 public encoders across three families (18 models total). These include six general protein language models (ProtBert~\citep{elnaggar2022prottrans}, ESM-2 150M/650M~\citep{lin2023esm2}, and ESM-C 300M/600M/6B~\citep{esmc2024}), six antibody language models (AbLang-H/L~\citep{olsen2022ablang}, AntiBERTy~\citep{ruffolo2021antiberty}, AntiBERTa2, AntiBERTa2-CSSP~\citep{barton2024antiberta2}, and IgBert~\citep{kenlay2024paired}), and two nanobody models (NanoBERT~\citep{hadsund2024nanobert} and VHHBERT~\citep{tsuruta2024vhhbert}). Every model is evaluated with frozen backbone weights under identical splits, seeds, and readout architectures. For \plm-RAR-600M, retrieval uses only the visible (masked) query input, excludes exact sequence matches and equal-length references matching all visible residues, and conditions deterministically on up to four retrieved references. Specifically, two endpoints are scored zero-shot (Natural VHH and Human VH FR), and nine train 3-seed frozen-backbone supervised heads (CDRInf, Thermo-seq, Thermo-tm, PolyRx, Paratope, SARS-2, hIL6, Affinity-seq, and Affinity-score). Eight further endpoints use nested linear probes (Ridge regression for External $T_m$, VHH Yield, and all five Humanization tasks, and L2 logistic regression for PSR), while De Novo Rerank uses a 3-seed concatenated linear readout (Appendix~\ref{app:eval_protocols}). AntiBERTa2-CSSP has no masked-language-modeling head for zero-shot NLL (marked N/A in \Cref{tab:plm_dim12}).

\subsubsection{Domain Specialization Transfers Across Model Scales and Biological Tasks}
\label{sec:plm_main}

\begin{figure}[!htbp]
  \centering
  \includegraphics[width=\textwidth]{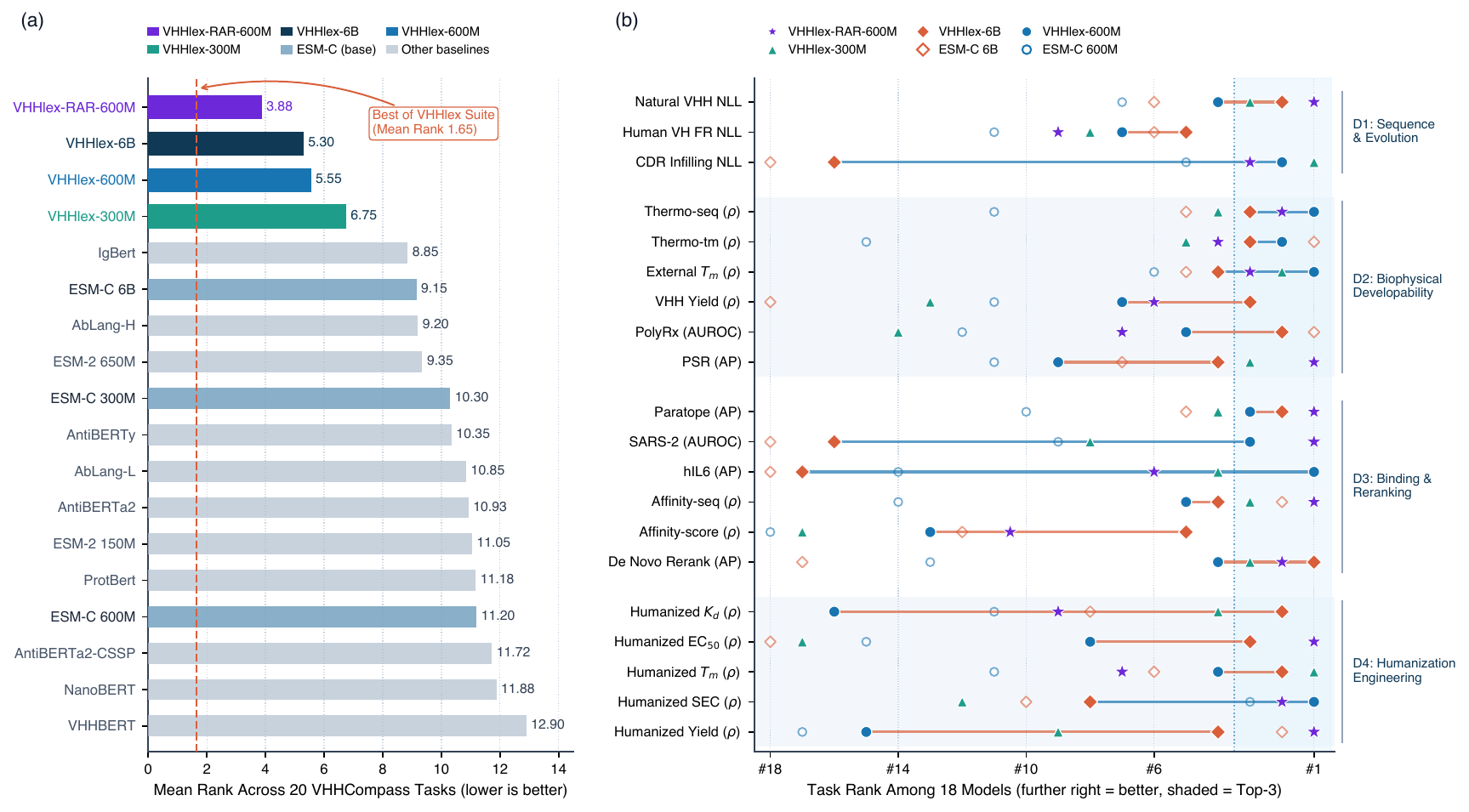}
  \caption{%
    \textbf{Overall multi-task ranking and scale complementarity on \bench{}.}
    \textbf{(a)} Mean rank across all 20 primary \bench{} tasks (lower is better). The single-sequence \plm-6B (5.30), \plm-600M (5.55), and \plm-300M (6.75) models outperform all 14 public baselines, and retrieval-augmented \plm-RAR-600M (3.88) ranks first overall across 18 models. The dashed coral line indicates the virtual best-of-four complementarity envelope across the \plm{} suite (mean rank 1.65).
    \textbf{(b)} Per-task rank comparison across all four dimensions (further right is better, shaded band marks Top-3). Hollow markers show base ESM-C 600M and ESM-C 6B ranks, while filled markers highlight \plm-300M, \plm-600M, \plm-6B, and \plm-RAR-600M gains and their complementary task coverage.%
  }
  \label{fig:plm_complementarity}
\end{figure}

\Cref{tab:plm_dim12} and \Cref{tab:plm_dim34} present the complete benchmark results across all four dimensions of \bench{}, and \Cref{fig:plm_complementarity}a summarizes overall multi-task rankings across all 18 evaluated models.

\begin{table}[!htbp]
  \centering
  \caption{\textbf{Main \bench{} results: Dimensions 1 \& 2 (Sequence Modeling and Biophysical Developability).} Best value per column is \best{bold}, and second best is \second{underlined}. Arrows indicate better direction. Multi-seed standard deviations are omitted for compactness (all supervised tasks average seeds 42--44). N/A denotes an absent masked-language-modeling head.}
  \label{tab:plm_dim12}
  \scriptsize
  \setlength{\tabcolsep}{2.6pt}
  \resizebox{\textwidth}{!}{%
  \begin{tabular}{@{}l ccc ccccccccc@{}}
    \toprule
    & \multicolumn{3}{c}{\textbf{Dim.\ 1: Sequence \& Evolution}} & \multicolumn{9}{c}{\textbf{Dim.\ 2: Biophysical Developability \& Stability}} \\
    \cmidrule(lr){2-4}\cmidrule(lr){5-13}
    \textbf{Model} & VHH & HuVH & CDRInf & Th-seq & Th-tm & Ext $T_m$ & MAE & RMSE & $R^2$ & Yield & PolyRx & PSR \\
     & NLL$\downarrow$ & NLL$\downarrow$ & NLL$\downarrow$ & $\rho\uparrow$ & $\rho\uparrow$ & $\rho\uparrow$ & $^{\circ}\mathrm{C}\downarrow$ & $^{\circ}\mathrm{C}\downarrow$ & $\uparrow$ & $\rho\uparrow$ & AUC$\uparrow$ & AP$\uparrow$ \\
    \midrule
    \multicolumn{13}{l}{\textit{General Protein Language Models}} \\
    ProtBert & 1.2672 & 0.4251 & 2.0833 & 0.5404 & 0.7020 & 0.5052 & 6.904 & 8.160 & 0.1763 & \second{0.3812} & 0.8404 & 0.8131 \\
    ESM-2 150M & 1.8797 & 1.3616 & 2.1045 & 0.7059 & 0.7126 & 0.5942 & 5.828 & 7.318 & 0.3374 & 0.1760 & 0.8373 & 0.8065 \\
    ESM-2 650M & 1.6116 & 0.8555 & 2.1063 & 0.6750 & 0.6704 & 0.4359 & 6.823 & 8.416 & 0.1238 & 0.1675 & 0.8465 & 0.8226 \\
    ESM-C 300M & 1.1621 & 0.4909 & 2.0711 & 0.5767 & 0.6406 & 0.5253 & 6.308 & 8.013 & 0.2057 & 0.2800 & 0.8171 & \second{0.8356} \\
    ESM-C 600M & 1.1271 & 0.4430 & 2.0743 & 0.5932 & 0.6447 & 0.6381 & 5.328 & 7.105 & 0.3754 & 0.2373 & 0.8444 & 0.8242 \\
    ESM-C 6B & 1.0622 & 0.3567 & 2.2582 & 0.7149 & \best{0.7804} & 0.6499 & 5.078 & 6.783 & 0.4308 & 0.1474 & \best{0.8677} & 0.8272 \\
    \midrule
    \multicolumn{13}{l}{\textit{Antibody Language Models}} \\
    AbLang-H & 1.4849 & \second{0.2647} & 2.1617 & 0.7111 & 0.6578 & 0.2779 & 7.209 & 8.812 & 0.0393 & 0.2538 & 0.8601 & 0.8334 \\
    AbLang-L & 3.2274 & 3.3090 & 2.1716 & 0.6432 & 0.7511 & $-$0.0575 & 11.158 & 14.819 & $-$1.7169 & 0.2882 & 0.8568 & 0.8099 \\
    AntiBERTy & 1.1609 & 0.2732 & 2.1573 & 0.5415 & 0.6441 & 0.3565 & 7.151 & 8.510 & 0.1040 & 0.2322 & 0.8461 & 0.8266 \\
    AntiBERTa2 & 1.4924 & 0.2707 & 2.1983 & 0.5653 & 0.6396 & 0.3297 & 7.187 & 8.559 & 0.0936 & 0.2454 & 0.8503 & 0.8257 \\
    AntiBERTa2-CSSP & N/A & N/A & 2.1945 & 0.5667 & 0.6602 & 0.4196 & 6.989 & 8.301 & 0.1475 & 0.1507 & 0.8511 & 0.8201 \\
    IgBert & 1.1608 & \best{0.2578} & 2.1170 & 0.6221 & 0.6735 & 0.5344 & 7.350 & 9.079 & $-$0.0199 & \best{0.3942} & 0.8508 & 0.8301 \\
    \midrule
    \multicolumn{13}{l}{\textit{Nanobody Language Models}} \\
    NanoBERT & 1.0555 & 1.3286 & 2.1086 & 0.5703 & 0.6650 & 0.1435 & 9.294 & 11.460 & $-$0.6248 & 0.1774 & 0.8419 & 0.8144 \\
    VHHBERT & 2.2939 & 2.5483 & 2.2352 & 0.5796 & 0.7235 & 0.2706 & 7.012 & 8.757 & 0.0513 & 0.2603 & 0.8413 & 0.8090 \\
    \midrule
    \multicolumn{13}{l}{\textit{Ours (\plm{})}} \\
    \plm-300M & 0.7691 & 0.3588 & \best{1.9761} & 0.7402 & 0.7569 & \second{0.7389} & \best{4.397} & \best{5.729} & \best{0.5939} & 0.2122 & 0.8414 & 0.8350 \\
    \plm-600M & 0.8161 & 0.3582 & \second{1.9791} & \best{0.7642} & \second{0.7793} & \best{0.7464} & \second{4.595} & \second{6.004} & \second{0.5540} & 0.2606 & 0.8533 & 0.8258 \\
    \plm-6B & \second{0.7587} & 0.3432 & 2.2331 & 0.7606 & 0.7743 & 0.6754 & 5.212 & 6.361 & 0.4994 & 0.2890 & \second{0.8650} & 0.8343 \\
    \plm-RAR-600M & \best{0.3551} & 0.3760 & 1.9906 & \second{0.7608} & 0.7692 & 0.7000 & 5.229 & 6.203 & 0.5240 & 0.2614 & 0.8509 & \best{0.8396} \\
    \bottomrule
  \end{tabular}}
\end{table}

\begin{table}[!htbp]
  \centering
  \caption{\textbf{Main \bench{} results: Dimensions 3 \& 4 (Antigen Binding \& Candidate Reranking, and Humanization Engineering).} Best value per column is \best{bold}, and second best is \second{underlined}. De Novo Rerank reports 3-seed mean 17-fold leave-one-target-out Macro AP ($\uparrow$), and all Humanization endpoints report source-macro Spearman's $\rho$ ($\uparrow$) under strict leave-one-source-out and $\ge 90\%$ family isolation.}
  \label{tab:plm_dim34}
  \scriptsize
  \setlength{\tabcolsep}{3.1pt}
  \resizebox{\textwidth}{!}{%
  \begin{tabular}{@{}l cccccc ccccc@{}}
    \toprule
    & \multicolumn{6}{c}{\textbf{Dim.\ 3: Antigen Binding \& Candidate Reranking}} & \multicolumn{5}{c}{\textbf{Dim.\ 4: Humanization Engineering ($\rho\uparrow$)}} \\
    \cmidrule(lr){2-7}\cmidrule(lr){8-12}
    \textbf{Model} & Paratope & SARS-2 & hIL6 & Aff-seq & Aff-scr & De Novo & Hu-$K_d$ & Hu-$\mathrm{EC}_{50}$ & Hu-$T_m$ & Hu-SEC & Hu-Yield \\
     & AP$\uparrow$ & AUC$\uparrow$ & AP$\uparrow$ & $\rho\uparrow$ & $\rho\uparrow$ & AP$\uparrow$ & $\rho\uparrow$ & $\rho\uparrow$ & $\rho\uparrow$ & $\rho\uparrow$ & $\rho\uparrow$ \\
    \midrule
    \multicolumn{12}{l}{\textit{General Protein Language Models}} \\
    ProtBert & 0.6995 & 0.8636 & 0.7115 & 0.1328 & 0.1307 & 0.1709 & $-$0.0839 & $-$0.0370 & $-$0.1345 & 0.0070 & 0.0436 \\
    ESM-2 150M & 0.7266 & 0.8721 & 0.6001 & 0.1803 & \second{0.1470} & 0.1564 & 0.0696 & $-$0.1228 & 0.0405 & $-$0.0972 & $-$0.3564 \\
    ESM-2 650M & 0.7144 & \second{0.8805} & 0.6353 & 0.1831 & 0.1288 & 0.1709 & 0.1353 & 0.0524 & 0.6905 & $-$0.0204 & 0.0669 \\
    ESM-C 300M & 0.7125 & 0.8501 & 0.5886 & 0.1754 & 0.1050 & 0.1587 & 0.1021 & 0.1094 & 0.4762 & $-$0.1310 & 0.1840 \\
    ESM-C 600M & 0.7191 & 0.8576 & 0.5526 & 0.1650 & 0.0772 & 0.1663 & $-$0.0177 & $-$0.2704 & 0.1107 & 0.2784 & $-$0.2228 \\
    ESM-C 6B & 0.7439 & 0.6950 & 0.2319 & \second{0.1980} & 0.1183 & 0.1541 & 0.0465 & $-$0.4575 & 0.4976 & $-$0.0160 & \second{0.2613} \\
    \midrule
    \multicolumn{12}{l}{\textit{Antibody Language Models}} \\
    AbLang-H & 0.7249 & 0.8478 & 0.7436 & 0.1855 & 0.1375 & 0.1413 & $-$0.0335 & $-$0.0811 & 0.5060 & $-$0.2405 & 0.0150 \\
    AbLang-L & 0.6999 & 0.7986 & 0.5024 & 0.1849 & \best{0.1584} & 0.1617 & \best{0.2150} & \second{0.2094} & $-$0.0643 & $-$0.1275 & 0.0338 \\
    AntiBERTy & 0.7235 & 0.8177 & 0.5547 & 0.1716 & 0.1430 & 0.1757 & 0.1888 & 0.0236 & $-$0.1071 & $-$0.3353 & 0.2182 \\
    AntiBERTa2 & 0.7188 & 0.8260 & 0.6153 & 0.1791 & 0.1234 & 0.1825 & $-$0.0664 & 0.0188 & 0.2429 & 0.1743 & 0.0019 \\
    AntiBERTa2-CSSP & 0.7244 & 0.8318 & 0.5769 & 0.1571 & 0.1062 & 0.1845 & $-$0.1791 & $-$0.1072 & 0.0631 & 0.1176 & 0.1859 \\
    IgBert & 0.7116 & 0.8660 & 0.7356 & 0.1844 & 0.1044 & 0.1804 & $-$0.1510 & $-$0.3455 & 0.0024 & 0.2407 & 0.1778 \\
    \midrule
    \multicolumn{12}{l}{\textit{Nanobody Language Models}} \\
    NanoBERT & 0.7047 & 0.8726 & \second{0.7466} & 0.1042 & 0.1288 & 0.1703 & $-$0.0211 & $-$0.1443 & $-$0.1631 & $-$0.3601 & 0.2151 \\
    VHHBERT & 0.6817 & 0.7697 & 0.5136 & 0.1597 & 0.1324 & 0.1788 & 0.0374 & $-$0.2194 & 0.3321 & 0.1594 & $-$0.1502 \\
    \midrule
    \multicolumn{12}{l}{\textit{Ours (\plm{})}} \\
    \plm-300M & 0.7564 & 0.8589 & 0.7435 & 0.1967 & 0.0957 & 0.1905 & 0.1358 & $-$0.4028 & \best{0.7560} & $-$0.0317 & 0.1142 \\
    \plm-600M & 0.7569 & 0.8747 & \best{0.7602} & 0.1857 & 0.1084 & 0.1865 & $-$0.1166 & $-$0.0111 & 0.6488 & \best{0.3379} & $-$0.1103 \\
    \plm-6B & \second{0.7594} & 0.7738 & 0.4586 & 0.1920 & 0.1347 & \best{0.2330} & \second{0.1972} & 0.1608 & \second{0.7262} & 0.0213 & 0.2159 \\
    \plm-RAR-600M & \best{0.7680} & \best{0.9047} & 0.7288 & \best{0.1984} & 0.1234 & \second{0.2130} & 0.0425 & \best{0.2717} & 0.4845 & \second{0.2926} & \best{0.3152} \\
    \bottomrule
  \end{tabular}}
\end{table}

Across a 20-fold range in parameter count (and with the retrieval-augmented 600M variant), five main findings emerge:
\begin{itemize}
  \item \textbf{Overall lead over all 14 public baselines.} Across the 20 primary tasks, all three single-sequence \plm{} scales outperform every public baseline among 18 evaluated models: \textbf{\plm-6B (mean rank 5.30)}, \textbf{\plm-600M (5.55)}, and \textbf{\plm-300M (6.75)}, well ahead of the strongest antibody LM (IgBert at 8.85, AbLang-H at 9.20), general PLM (ESM-C 6B at 9.15, ESM-2 650M at 9.35), and nanobody LM (NanoBERT at 11.88, VHHBERT at 12.90). Notably, both \plm-600M (5.55) and \plm-300M (6.75) achieve substantially better overall mean ranks than ESM-C 6B (9.15), despite 10$\times$ and 20$\times$ fewer parameters, respectively. Adding repertoire retrieval further lifts \textbf{\plm-RAR-600M to \#1 overall (mean rank 3.88)}, placing all four \plm{} models in the top four positions. Under the frozen-representation evaluation considered here, these results highlight the substantial impact of domain specialization on downstream utility, even in comparison with large increases in general-purpose model capacity.
  \item \textbf{Consistent gains over matched ESM-C backbones.} Continued pretraining on \corpus{} lifts every single-sequence parameter tier over its matched ESM-C initialization. \plm-300M improves over ESM-C 300M on \textbf{15 of 20} primary tasks (18-model mean rank $10.30 \to 6.75$, $+3.55$ positions), with major gains on External $T_m$ ($\rho$: $0.5253 \to 0.7389$, $R^2$: $0.2057 \to 0.5939$, MAE: $6.308 \to 4.397\,^{\circ}\mathrm{C}$), Humanized $T_m$ ($0.4762 \to 0.7560$), Thermo-seq ($0.5767 \to 0.7402$), hIL6 AP ($0.5886 \to 0.7435$), CDRInf ($2.0711 \to 1.9761$), and De Novo Rerank AP ($0.1587 \to 0.1905$). \plm-600M improves over ESM-C 600M on \textbf{19 of 20} primary tasks (mean rank $11.20 \to 5.55$, $+5.65$ positions), led by hIL6 AP ($0.5526 \to 0.7602$), Thermo-seq ($0.5932 \to 0.7642$), Thermo-tm ($0.6447 \to 0.7793$), External $T_m$ ($R^2$: $0.3754 \to 0.5540$), and Humanized $T_m$ ($0.1107 \to 0.6488$). Likewise, \plm-6B improves over ESM-C 6B on \textbf{16 of 20} primary tasks (mean rank $9.15 \to 5.30$, $+3.85$ positions), with large gains on Humanized $\mathrm{EC}_{50}$ ($-0.4575 \to +0.1608$), Humanized $T_m$ ($0.4976 \to 0.7262$), Humanized $K_d$ ($0.0465 \to 0.1972$), hIL6 AP ($0.2319 \to 0.4586$), VHH Yield ($0.1474 \to 0.2890$), and De Novo Rerank AP ($0.1541 \to 0.2330$, ranking \#1 overall and improving on 14 of 17 targets).
  \item \textbf{Balanced camelid VHH and human VH framework modeling.} Existing camelid-only nanobody encoders degrade on human VH frameworks (NanoBERT NLL 1.3286, VHHBERT 2.5483). Conversely, human-focused antibody LMs lag on natural camelid VHH likelihood (AbLang-H 1.4849, AntiBERTa2 1.4924). By contrast, \plm-6B, \plm-300M, and \plm-600M achieve strong Natural VHH NLL scores (\second{0.7587}, 0.7691, and 0.8161) while \emph{simultaneously improving} Human VH FR NLL over their ESM-C initializations ($0.3567 \to 0.3432$ for 6B, $0.4430 \to 0.3582$ for 600M, and $0.4909 \to 0.3588$ for 300M), supporting our dual-repertoire design (with \plm-RAR-600M reaching \textbf{0.3551} on Natural VHH NLL and 0.3760 on Human VH FR NLL).
  \item \textbf{Scale complementarity across the \plm{} suite.} Beyond outperforming all public baselines, \plm-300M, \plm-600M, and \plm-6B show strong complementarity across \bench{} (\Cref{fig:plm_complementarity}b). Within the three single-sequence tiers, \plm-6B leads 10 tasks, \plm-600M leads 6, and \plm-300M leads 4. Notably, \plm-300M achieves \#1 overall on CDRInf (1.9761), Humanized $T_m$ (0.7560), and External $T_m$ regression error (MAE $4.397\,^{\circ}\mathrm{C}$, RMSE $5.729\,^{\circ}\mathrm{C}$, $R^2 = 0.5939$), \plm-600M leads Thermo-seq (0.7642), External $T_m$ $\rho$ (0.7464), hIL6 (0.7602), and Humanized SEC (0.3379), and \plm-6B leads De Novo Rerank (0.2330) while maintaining strong zero-shot likelihood, PolyRx, VHH Yield, Affinity-score, and humanization performance. Overall, these task-dependent trade-offs largely reflect the relative strengths of their ESM-C initializations, preserving the base 600M vs.\ 6B preference on 14 of 20 tasks. Extending the 600M backbone with retrieval augmentation (\plm-RAR-600M) improves over \plm-600M on 11 of 20 tasks and ranks \#1 overall on seven endpoints (Natural VHH NLL 0.3551, PSR 0.8396, Paratope 0.7680, SARS-2 0.9047, Affinity-seq 0.1984, Humanized $\mathrm{EC}_{50}$ 0.2717, and Humanized Yield 0.3152), bringing the full four-model suite to top~1 on 14 tasks and top~2 on 17 tasks (virtual best-of-four mean rank \textbf{1.65}).
  \item \textbf{Repertoire-learned representations transfer to \emph{de novo} antibody designs.} A practical question for generative antibody discovery is whether representations learned from immune repertoires can help prioritize computationally designed candidates for experimental characterization. We examine this question using 2,445 SPR-measured designs generated by six independent methods across 17 targets, of which only 7.28\% are confirmed binders~\citep{benchbench2026}. Under leave-one-target-out cross-validation, all four \plm{} models occupy the top four positions among 18 evaluated encoders (\plm-6B 1st at 0.2330, \plm-RAR-600M 2nd at 0.2130, \plm-300M 3rd at 0.1905, and \plm-600M 4th at 0.1865), despite their corresponding ESM-C initializations ranking 15th, 13th, and 17th at 300M, 600M, and 6B, respectively (\Cref{tab:plm_dim34}, \Cref{fig:plm_complementarity}b). The most striking reversal occurs at 6B, where continued pretraining elevates the model from 17th to 1st place, improving target-macro AP from 0.1541 to 0.2330 (+51.2\%) and surpassing the strongest public baseline, AntiBERTa2-CSSP (0.1845), by 26.3\%. Gains are observed on 14 of 17 held-out targets, with a paired target-level bootstrap 95\% confidence interval of $[+0.0285, +0.1455]$ for the absolute improvement over ESM-C 6B. These findings extend the utility of repertoire specialization beyond naturally occurring antibody sequences, highlighting its potential to complement generative design through candidate prioritization. The present evaluation establishes retrospective within-target ranking performance, while antigen specificity and prospective screening utility remain to be established.
\end{itemize}

\subsubsection{Masking Strategy Ablation}
\label{sec:plm_masking}

To test how masking design affects VHH representations under matched training budgets, \Cref{tab:masking_ablation} compares our default \textbf{Random 15\%} objective against \textbf{Mixed-Span} and \textbf{CDR3-priority (25\%)} on \plm-600M. All three models share identical initialization, batching configuration, and CDR3-70 cluster-uniform sampling, and are evaluated across all 20 \bench{} tasks (including MAE, RMSE, and $R^2$ for External $T_m$).

\begin{table}[!htbp]
  \centering
  \caption{\textbf{Masking strategy ablation on \plm-600M across all 20 primary \bench{} tasks under matched training budgets.} Best value per column is \best{bold}, and supervised tasks report 3-seed means (seeds 42--44).}
  \label{tab:masking_ablation}
  \scriptsize
  \setlength{\tabcolsep}{2.6pt}
  \resizebox{\textwidth}{!}{%
  \begin{tabular}{@{}l ccc ccccccccc@{}}
    \toprule
    & \multicolumn{3}{c}{\textbf{Dim.\ 1: Sequence \& Evolution}} & \multicolumn{9}{c}{\textbf{Dim.\ 2: Biophysical Developability \& Stability}} \\
    \cmidrule(lr){2-4}\cmidrule(lr){5-13}
    \textbf{Masking Policy} & VHH & HuVH & CDRInf & Th-seq & Th-tm & Ext $T_m$ & MAE & RMSE & $R^2$ & Yield & PolyRx & PSR \\
     & NLL$\downarrow$ & NLL$\downarrow$ & NLL$\downarrow$ & $\rho\uparrow$ & $\rho\uparrow$ & $\rho\uparrow$ & $^{\circ}\mathrm{C}\downarrow$ & $^{\circ}\mathrm{C}\downarrow$ & $\uparrow$ & $\rho\uparrow$ & AUC$\uparrow$ & AP$\uparrow$ \\
    \midrule
    Random 15\% (default) & 0.8161 & 0.3582 & \best{1.9791} & 0.7642 & \best{0.7793} & 0.7464 & 4.595 & 6.004 & 0.5540 & 0.2606 & \best{0.8533} & 0.8258 \\
    Mixed-Span & 0.8359 & \best{0.3533} & 1.9898 & 0.7277 & 0.7540 & \best{0.7571} & \best{4.351} & \best{5.798} & \best{0.5841} & 0.2169 & 0.8527 & 0.8267 \\
    CDR3-priority (25\%) & \best{0.8129} & 0.3595 & 1.9863 & \best{0.7660} & 0.7281 & 0.7023 & 4.808 & 6.133 & 0.5347 & \best{0.2678} & 0.8516 & \best{0.8277} \\
    \bottomrule
  \end{tabular}}
  \vspace{5pt}

  \setlength{\tabcolsep}{3.1pt}
  \resizebox{\textwidth}{!}{%
  \begin{tabular}{@{}l cccccc ccccc@{}}
    \toprule
    & \multicolumn{6}{c}{\textbf{Dim.\ 3: Antigen Binding \& Candidate Reranking}} & \multicolumn{5}{c}{\textbf{Dim.\ 4: Humanization Engineering ($\rho\uparrow$)}} \\
    \cmidrule(lr){2-7}\cmidrule(lr){8-12}
    \textbf{Masking Policy} & Paratope & SARS-2 & hIL6 & Aff-seq & Aff-scr & De Novo & Hu-$K_d$ & Hu-$\mathrm{EC}_{50}$ & Hu-$T_m$ & Hu-SEC & Hu-Yield \\
     & AP$\uparrow$ & AUC$\uparrow$ & AP$\uparrow$ & $\rho\uparrow$ & $\rho\uparrow$ & AP$\uparrow$ & $\rho\uparrow$ & $\rho\uparrow$ & $\rho\uparrow$ & $\rho\uparrow$ & $\rho\uparrow$ \\
    \midrule
    Random 15\% (default) & \best{0.7569} & \best{0.8747} & 0.7602 & 0.1857 & 0.1084 & 0.1865 & $-$0.1166 & \best{$-$0.0111} & 0.6488 & \best{0.3379} & $-$0.1103 \\
    Mixed-Span & 0.7406 & 0.8681 & 0.7401 & 0.1759 & \best{0.1127} & 0.1792 & \best{$-$0.1139} & $-$0.1204 & 0.4571 & 0.0733 & \best{0.3693} \\
    CDR3-priority (25\%) & 0.7566 & 0.8611 & \best{0.7641} & \best{0.1957} & 0.0976 & \best{0.1954} & $-$0.1181 & $-$0.3062 & \best{0.7131} & 0.1624 & 0.0173 \\
    \bottomrule
  \end{tabular}}
\end{table}

Across all 20 primary tasks, all three masking policies substantially outperform all 14 public baselines (single-sequence 17-model mean ranks: 5.00 for Random 15\%, 5.75 for CDR3-priority, and 6.05 for Mixed-Span, vs.\ 8.00 for the best public baseline IgBert). Dual-repertoire pretraining and cluster-uniform sampling therefore drive most of the gain. Among the three objectives, \textbf{Random 15\%} delivers the strongest and most consistent overall performance, attaining the best single-sequence mean rank (\textbf{5.00}) and ranking last among the three policies on only 2 of 20 tasks (compared with 8 of 20 for CDR3-priority and 10 of 20 for Mixed-Span). By contrast, neither domain-motivated heuristic yields uniform gains along a single task dimension. Both instead trade broad consistency for scattered single-task peaks paired with notable regressions, such as CDR3-priority dropping on External $T_m$ and Humanized $\mathrm{EC}_{50}$ or Mixed-Span dropping on Humanized $T_m$, Humanized SEC, and residue-level tasks. Together, these results support standard Random 15\% masking as the most reliable general-purpose objective.

More broadly, the results illustrate the distinction between incorporating biological knowledge into a training objective and obtaining broadly transferable representations. The masking policies motivated by specific antibody regions produce heterogeneous effects across downstream endpoints, underscoring the importance of evaluating such choices across diverse biological measurements.

\subsubsection{\plm{}-Guided Differentiable CDR Redesign}
\label{sec:plm_guidance}

Beyond static property prediction on \bench{}, we evaluate whether \plm-600M directly improves gradient-based binder design when paired with a differentiable folding model. We adapt Biohub's differentiable binder design workflow~\citep{candido2026worldmodel,biohub2026binderdesign} to fixed-framework VHH CDR1--3 redesign across six VHH--antigen pairs (KN035, VHH3, anti-TNF, Ty1, IL-13, and MSLN, covering five distinct antigens). For each pair, the antigen sequence, target-matched VHH framework (FR1--FR4, drawn from a therapeutic VHH where available), and all three CDR loop lengths are held fixed, while only amino-acid logits at CDR positions are optimized for 150 steps with all model weights frozen.

At each step, a shared structural branch randomly selects one of two frozen ESMFold2-Fast checkpoints (Fast or Fast-Cutoff2025, sharing an internal ESM-C 6B encoder) to predict pairwise residue distance distributions and score intra-VHH contacts, interface contacts, and VHH compactness. The sole variable between arms is the external language model scorer, fixed throughout each trajectory to either ESM-C 6B or \plm-600M. Conditioned solely on the masked VHH sequence without the antigen, this scorer penalizes unlikely CDR residues given their VHH context, regularizing sequence compatibility rather than binding affinity. Structural and sequence gradients with respect to CDR logits are normalized separately to remove loss-scale differences and summed with weights 1.00 (structure) and 0.05 (sequence). For each pair and scorer, we run 100 trajectories, retain the single sequence with the highest late-stage ESMFold2-Fast ipTM per trajectory, and evaluate all 1,200 selected designs (6 pairs $\times$ 2 scorers $\times$ 100) using full ESMFold2. From full-ESMFold2 predictions only, we report ipTM, bidirectional interface predicted aligned error (iPAE, averaged over cross-chain residue pairs within 10~\AA{} heavy-atom distance), and mean CDR3 $\mathrm{C}\alpha$ pLDDT, applying an exploratory two-sided paired $t$-test across the six pair means ($\mathrm{df} = 5$).

\begin{table}[!htbp]
  \centering
  \caption{\textbf{Differentiable fixed-framework VHH CDR1--3 redesign with \plm-600M versus ESM-C 6B as the external sequence scorer.} Values report full-ESMFold2 means across 100 designs per target. Each block lists ESM-C 6B baselines and signed differences (\plm-600M minus ESM-C 6B, with \best{bold} indicating improvement). Relative changes compare unrounded six-pair means.}
  \label{tab:plm_cdr_guidance}
  \footnotesize
  \setlength{\tabcolsep}{4.8pt}
  \resizebox{\textwidth}{!}{%
  \begin{tabular}{@{}l cccccc c c@{}}
    \toprule
    \textbf{External Scorer} & \textbf{KN035} & \textbf{VHH3} & \textbf{anti-TNF} & \textbf{Ty1} & \textbf{IL-13} & \textbf{MSLN} & \textbf{Mean} & \textbf{\% vs.\ Base} \\
    \midrule
    \multicolumn{9}{@{}l}{\textit{Interface predicted TM-score (ipTM $\uparrow$, paired $t(5) = 6.570$, $p = 0.00123$)}} \\
    ESM-C 6B (baseline) & 0.7303 & 0.4259 & 0.1822 & 0.4633 & 0.4417 & 0.4477 & 0.4485 & 0.00\% \\
    \textbf{\plm-600M ($\Delta$)} & \best{$+$0.0448} & \best{$+$0.0243} & \best{$+$0.0354} & \best{$+$0.0347} & \best{$+$0.0460} & \best{$+$0.0137} & \best{$+$0.0331} & \best{$+$7.39\%} \\
    \midrule
    \multicolumn{9}{@{}l}{\textit{Interface predicted aligned error (iPAE, \AA{} $\downarrow$, paired $t(5) = -9.005$, $p = 0.000282$)}} \\
    ESM-C 6B (baseline) & 5.21 & 13.50 & 21.22 & 11.92 & 11.93 & 14.13 & 12.98 & 0.00\% \\
    \textbf{\plm-600M ($\Delta$)} & \best{$-$0.98} & \best{$-$0.80} & \best{$-$1.37} & \best{$-$0.93} & \best{$-$0.83} & \best{$-$0.62} & \best{$-$0.92} & \best{$-$7.09\%} \\
    \midrule
    \multicolumn{9}{@{}l}{\textit{CDR3 local confidence (CDR3 pLDDT $\uparrow$, paired $t(5) = 3.003$, $p = 0.0300$)}} \\
    ESM-C 6B (baseline) & 68.47 & 68.94 & 54.02 & 60.51 & 69.68 & 66.20 & 64.63 & 0.00\% \\
    \textbf{\plm-600M ($\Delta$)} & \best{$+$4.10} & \best{$+$0.21} & \best{$+$4.67} & \best{$+$0.91} & \best{$+$2.01} & \best{$+$1.32} & \best{$+$2.20} & \best{$+$3.41\%} \\
    \bottomrule
  \end{tabular}}
\end{table}

As shown in \Cref{tab:plm_cdr_guidance}, replacing ESM-C 6B with \plm-600M improves full-ESMFold2 structural confidence on every VHH--antigen pair across all three endpoints. With equal weight across the six pairs, mean ipTM rises from 0.4485 to 0.4817 ($+7.39\%$, $p = 0.00123$), mean iPAE decreases from 12.98 to 12.06~\AA{} ($-7.09\%$, $p = 0.000282$), and mean CDR3 pLDDT increases from 64.63 to 66.84 ($+3.41\%$, $p = 0.0300$). Thus, substituting \plm-600M for a general protein language prior provides stronger VHH sequence regularization during differentiable structural optimization, guiding CDR updates toward higher-confidence interfaces and loop conformations.

The consistency of the observed differences across all six antibody--antigen pairs is particularly informative. The comparison holds the structural component of the computational workflow fixed and changes the external sequence model, allowing the contribution of the two sequence representations to be examined within a shared structural setting.
These findings illustrate the compatibility of repertoire-specific sequence modeling with structure-based computational methods. The observed improvements concern predicted structural confidence across the six evaluated pairs, and their relationship to experimentally measured binding and biophysical properties remains to be established.

\subsection{Antigen-Conditioned VHH Generation}
\label{sec:exp_gen}
The preceding redesign setting assumes that an antibody framework has already been specified. A complementary question concerns the extent to which full-length single-domain antibody sequences can be generated when the available input consists of the target antigen sequence alone.
We investigate this setting through \genmodel{}, which models the complete antibody variable domain without requiring a predefined framework template. This formulation expands the scope of sequence-native modeling from evaluating existing antibody sequences to generating full-length sequence proposals under antigen conditioning.

\subsubsection{Evaluation Protocol}
\label{sec:gen_protocol}

We evaluate generated VHHs by co-folding each antigen--VHH pair with official AlphaFold~3 v3.0.5~\citep{abramson2024af3} and scoring complex interface confidence via ipTM. 
To define an evaluation subset in which reference complexes receive high structural confidence under the same computational protocol, we first co-fold all 1,097 ground-truth pairs in the antigen-cluster-isolated test set.
Each run uses a fixed random seed, 10 recycles, full MSA search, no structural templates, and 5 diffusion samples, selecting the top-ranked sample by AlphaFold~3's native ranking score. Retaining high-confidence references with mean complex $\mathrm{C}\alpha$ pLDDT $\ge 70$ and reference $\mathrm{ipTM} \ge 0.8$ yields the final test set of 124 antigen--VHH pairs spanning 87 distinct antigens, 72 distinct reference VHHs, and 14 held-out antigen clusters (mean reference ipTM $= 0.8561$).

For each test record, a model generates $K = 8$ candidate VHH sequences conditioned on the target antigen, and every candidate is co-folded under the identical AlphaFold~3 protocol. Pair-weighted averages can be dominated by a few large clusters: here, the top three clusters comprise 89 of 124 pairs (71.8\%, with 40, 25, and 24 pairs). We therefore report antigen-cluster-level hit rates across the 14 held-out clusters, counting a cluster as hit when at least one pair within it meets the criterion (using unrounded AF3 ipTM scores):
\begin{itemize}
  \item \textbf{Relative Cluster Hit Rate@1 / @8 ($\uparrow$):} fraction of the 14 test antigen clusters where the first generated candidate (@1) or best of 8 candidates (@8) achieves $\mathrm{ipTM}_{\text{gen}} \ge \mathrm{ipTM}_{\text{ref}}$ for its paired reference complex.
  \item \textbf{Cluster Hit Rate ($\mathrm{ipTM} > 0.8$)@1 / @8 ($\uparrow$):} fraction of the 14 test antigen clusters where the first (@1) or best-of-8 (@8) generated candidate strictly exceeds $\mathrm{ipTM} > 0.8$.
\end{itemize}
To track scaling beyond discrete 14-cluster counts, we also report Cluster-Macro Best-of-8 ipTM, the unweighted average across all 14 clusters of each cluster's mean best-of-8 generated ipTM.

\subsubsection{Main Comparison Against Generative Baselines}
\label{sec:gen_main}

\Cref{tab:gen_main} compares our flagship autoregressive model \genmodel{} (\genmodel-R48, 48-layer Antigen Conditioner) against seven 3D structure-based baselines: RFantibody~\citep{bennett2025rfantibody}, BoltzGen~\citep{stark2025boltzgen}, RFD4-Proteina~\citep{corley2026rfd4proteina}, IgGM~\citep{wang2025iggm}, DiffAb~\citep{luo2022diffab}, AbX~\citep{zhu2024abx}, and RFdiffusion~\citep{watson2023rfdiffusion}. All seven baselines run under a shared blind IMGT CDR1--3 design protocol (\Cref{app:gen_baselines}). Each receives the 3D antigen structure and the target VHH framework (3D coordinates for six baselines, sequence for IgGM) extracted from the AlphaFold~3 reference complex. Reference CDR sequences, lengths, coordinates, epitope annotations, and the source antigen--VHH relative pose are completely removed. By contrast, \genmodel{} conditions solely on the target antigen sequence and generates full-length VHHs \emph{de novo}. All methods share the identical 124-pair, 14-cluster AlphaFold~3 v3.0.5 evaluation, with failed generations in RFD4-Proteina (56 candidates) and DiffAb (4 candidates) counted as misses without reducing the 14-cluster denominator.

\begin{table}[!htbp]
  \centering
  \caption{\textbf{Antigen-conditioned VHH generation on the held-out test set (124 pairs, 87 antigens, and 14 antigen clusters, mean reference ipTM $= 0.8561$).} All candidates are co-folded with AlphaFold~3 v3.0.5 under identical settings. Best value per column is \best{bold}, and second best is \second{underlined} (ties receive identical formatting). All seven baselines condition on predicted 3D antigen structures and fixed VHH frameworks to redesign CDR1--3 (without epitope annotations or source poses), whereas \genmodel{} takes only the antigen sequence (encoded internally via frozen single-chain encoders) and generates full-length VHHs \emph{de novo} without any framework template.}
  \label{tab:gen_main}
  \scriptsize
  \setlength{\tabcolsep}{4.2pt}
  \resizebox{\textwidth}{!}{%
  \begin{tabular}{@{}l l cccc@{}}
    \toprule
    \textbf{Model} & \textbf{Conditioning Input} & \textbf{Rel.\ Cluster} & \textbf{Rel.\ Cluster} & \textbf{Cluster Hit} & \textbf{Cluster Hit} \\
     & \textbf{(Antigen / Framework)} & \textbf{Hit@1 $\uparrow$} & \textbf{Hit@8 $\uparrow$} & \textbf{(ipTM $> 0.8$)@1 $\uparrow$} & \textbf{(ipTM $> 0.8$)@8 $\uparrow$} \\
    \midrule
    RFantibody~\citep{bennett2025rfantibody} & 3D Ag + 3D FR & \second{7.14\% (1/14)} & \second{21.43\% (3/14)} & \best{14.29\% (2/14)} & \best{42.86\% (6/14)} \\
    BoltzGen~\citep{stark2025boltzgen} & 3D Ag + 3D FR & \second{7.14\% (1/14)} & \best{35.71\% (5/14)} & \best{14.29\% (2/14)} & \best{42.86\% (6/14)} \\
    RFD4-Proteina~\citep{corley2026rfd4proteina} & 3D Ag + 3D FR & \best{14.29\% (2/14)} & 14.29\% (2/14) & \best{14.29\% (2/14)} & \best{42.86\% (6/14)} \\
    IgGM~\citep{wang2025iggm} & 3D Ag + FR seq. & \second{7.14\% (1/14)} & 7.14\% (1/14) & \second{7.14\% (1/14)} & \second{35.71\% (5/14)} \\
    DiffAb~\citep{luo2022diffab} & 3D Ag + 3D FR & \second{7.14\% (1/14)} & 14.29\% (2/14) & \best{14.29\% (2/14)} & \second{35.71\% (5/14)} \\
    AbX~\citep{zhu2024abx} & 3D Ag + 3D FR & \second{7.14\% (1/14)} & 14.29\% (2/14) & \second{7.14\% (1/14)} & 28.57\% (4/14) \\
    RFdiffusion~\citep{watson2023rfdiffusion} & 3D Ag + 3D FR & 0.00\% (0/14) & 7.14\% (1/14) & \second{7.14\% (1/14)} & 21.43\% (3/14) \\
    \midrule
    \textbf{\genmodel{} (ours)} & \textbf{Ag sequence only} & \best{14.29\% (2/14)} & \second{21.43\% (3/14)} & \best{14.29\% (2/14)} & \second{35.71\% (5/14)} \\
    \bottomrule
  \end{tabular}}
\end{table}

Two main findings emerge:
\begin{itemize}
  \item \textbf{Top-ranked single-shot (@1) cluster hit rates.} \genmodel{} ties for \#1 overall on both top-1 metrics. It reaches 14.29\% (2/14) on Relative Cluster Hit@1, tying RFD4-Proteina and surpassing the remaining six baselines. On Cluster Hit ($\mathrm{ipTM} > 0.8$)@1, it also reaches 14.29\% (2/14), tying RFantibody, BoltzGen, RFD4-Proteina, and DiffAb while leading IgGM, AbX, and RFdiffusion.
  \item \textbf{Competitive multi-sample (@8) coverage.} At 8 samples per target, \genmodel{} ties RFantibody for \#2 on Relative Cluster Hit@8 at 21.43\% (3/14). It exceeds RFD4-Proteina, DiffAb, and AbX (14.29\% each) as well as IgGM and RFdiffusion (7.14\% each), trailing only BoltzGen (35.71\%, 5/14). On Cluster Hit ($\mathrm{ipTM} > 0.8$)@8, \genmodel{} achieves 35.71\% (5/14), matching IgGM and DiffAb, exceeding AbX (28.57\%) and RFdiffusion (21.43\%), and standing one cluster behind RFantibody, BoltzGen, and RFD4-Proteina (42.86\%, 6/14).
\end{itemize}

\subsubsection{Scaling the Antigen Conditioner (\genmodel-R8 to \genmodel-R48)}
\label{sec:gen_scaling}

To evaluate how conditioning capacity affects generation on unseen antigen clusters, we scale the Antigen Conditioner depth across four tiers over a $6\times$ parameter range: \genmodel-R8 (8 layers, 105.5M parameters), \genmodel-R16 (16 layers, 210.9M), \genmodel-R32 (32 layers, 421.8M), and \genmodel-R48 (48 layers, 632.7M). The ProGen3-762M decoder architecture, frozen antigen encoders, block width ($d = 768$), cross-attention heads ($H = 12$), FFN dimension ($3{,}072$), training data (360,027 pairs), optimizer schedule, and validation-based checkpoint selection remain identical across all four runs.

\begin{figure}[!htbp]
  \centering
  \includegraphics[width=\textwidth]{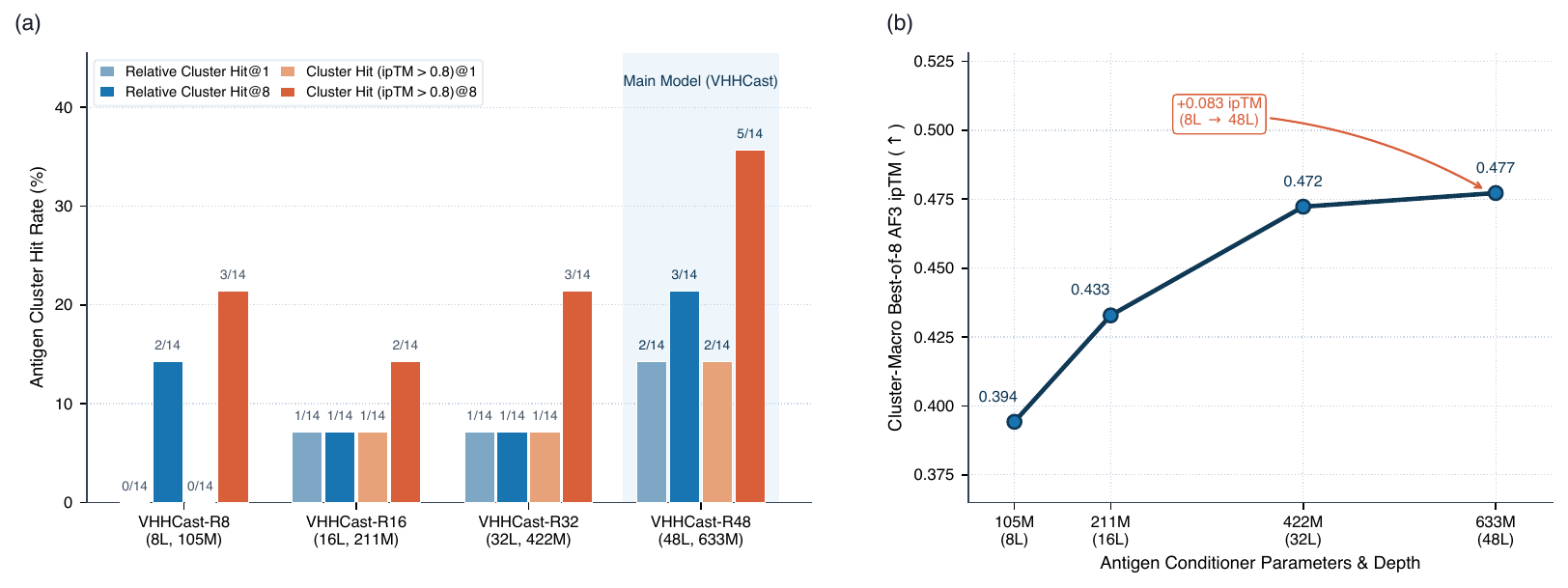}
  \caption{%
    \textbf{Scaling the Antigen Conditioner improves antigen-conditioned VHH generation across held-out antigen clusters.}
    \textbf{(a)} All four discrete cluster-level hit rates across the 14 held-out antigen clusters in the test set, peaking consistently at \genmodel-R48 (48 layers, 633M Antigen Conditioner parameters).
    \textbf{(b)} Continuous cluster-macro best-of-8 AlphaFold~3 ipTM across all 14 held-out antigen clusters climbs monotonically across all four Antigen Conditioner depths ($0.394 \to 0.477$, $+0.083$).%
  }
  \label{fig:reasoner_scaling}
\end{figure}

As shown in \Cref{fig:reasoner_scaling}, scaling the Antigen Conditioner yields a clear, consistent progression in structural interface quality:
\begin{itemize}
  \item \textbf{Monotonic continuous interface confidence gains.} Cluster-macro best-of-8 AF3 ipTM across all 14 held-out clusters increases at every scale step: $0.3943 \to 0.4328 \to 0.4723 \to 0.4772$ ($+0.0829$ from R8 to R48).
  \item \textbf{Broadest cluster-level hit coverage at 48 layers.} Discrete 14-cluster counts show modest step-to-step variance at intermediate depths, where each cluster represents $7.14\%$. At 48 layers, however, \genmodel-R48 leads simultaneously on \emph{all four} cluster hit-rate metrics. It doubles top-1 hits to 2/14 (14.29\%) under both relative and absolute criteria, raises Relative Cluster Hit@8 to 3/14 (21.43\%), and lifts Cluster Hit ($\mathrm{ipTM} > 0.8$)@8 from 3/14 (21.43\%) to 5/14 (35.71\%).
\end{itemize}

The continuous and threshold-based metrics reveal complementary aspects of the observed scaling behavior. Most of the improvement in cluster-macro interface confidence occurs between R8 and R32, with a comparatively small additional increase from R32 to R48. Over the latter interval, however, the number of clusters exceeding the absolute confidence threshold increases from three to five.
This divergence illustrates how changes in average prediction confidence and coverage at a fixed threshold can convey different information about generative model behavior. Given the limited number of antigen clusters, these trends should be interpreted as descriptive observations within the evaluated model family.
\section{Discussion and Conclusion}
\label{sec:discussion}

\paragraph{Key Takeaways.}
Our findings highlight four broader questions concerning the development, evaluation, and application of foundation models for single-domain antibodies.

\medskip
\noindent\textbf{What constitutes meaningful data scaling in immune repertoires?}
The relationship between dataset size and biological diversity is particularly complex in adaptive immune repertoires. Clonal expansion, recurrent germline usage, and biological selection produce strongly nonuniform distributions of antibody sequences. Our analysis of \corpus{} (\Cref{sec:data}) demonstrates that two repertoires containing comparable numbers of unique domains can contribute substantially different amounts of family-level sequence diversity. At matched sampling depths, expanding across biological repertoires yields $1.38$--$1.57\times$ as many additional CDR3-70 clusters as continued sampling within the original repertoire. Furthermore, changing the sampling unit from individual sequences to sequence clusters reverses the dominant biological source in the combined collection. These observations motivate a broader view of antibody dataset scaling in which repertoire origin, marginal diversity, and effective sampling composition are considered alongside raw sequence counts.

\medskip
\noindent\textbf{How does domain specialization interact with model scale?}
Across three model capacities spanning a 20-fold parameter range, domain-specific continued pretraining yields broad improvements over the corresponding general-purpose ESM-C initializations on \bench{} (\Cref{sec:exp_plm}). Of the 20 evaluated endpoints, 19 improve at two or more model scales, whereas only six exhibit strictly monotonic improvements with increasing model size. Although \plm-6B achieves the strongest aggregate ranking among the single-sequence tiers, smaller models lead on half of the evaluated endpoints within that group, and each scale achieves the best mean rank in at least one of the four task dimensions. Augmenting the 600M encoder with repertoire retrieval (\plm-RAR-600M) further attains the top overall rank across all 18 evaluated models (mean rank 3.88), indicating that retrieval conditioning provides an effective complement to parameter scaling. These findings suggest that the benefits of domain specialization transfer broadly across model capacities, while the utility of additional model capacity remains strongly endpoint-dependent. This distinction has practical implications for model selection across heterogeneous antibody engineering objectives and motivates further investigation of cross-scale ensembling and distillation.

\medskip
\noindent\textbf{What does generalization mean in antibody engineering?}
Antibody engineering encompasses multiple forms of distribution shift, including variation across sequence families, experimental studies, therapeutic lineages, and antigen targets. Each setting places distinct demands on learned representations, which are only partially captured by conventional random or sequence-level evaluation splits. \bench{} (\Cref{sec:exp_plm}) provides a common framework for examining these complementary forms of generalization. In particular, the retrospective evaluation of experimentally characterized \emph{de novo} designs extends the analysis to sequences produced by independent computational methods, providing evidence that representations learned from immune repertoires retain predictive utility beyond naturally occurring antibody sequences. Explicitly distinguishing these evaluation settings is essential for interpreting benchmark performance and establishing the practical scope of antibody foundation models.

\medskip
\noindent\textbf{How far can sequence-native modeling extend beyond retrospective prediction?}
Our results examine sequence-native modeling across three distinct settings, encompassing retrospective property prediction, integration with structure-based computational redesign, and antigen-conditioned generation of complete variable-domain sequences. In differentiable fixed-framework CDR redesign (\Cref{sec:plm_guidance}), \plm-600M outperforms ESM-C 6B as an external sequence prior under the evaluated computational protocol, suggesting that domain specialization can remain valuable even when sequence representations are embedded within an iterative design process. In parallel, scaling the Antigen Conditioner in \genmodel{} (\Cref{sec:exp_gen}) reveals a promising direction for sequence-native, full-length \emph{de novo} VHH generation. Together, these results illustrate complementary roles for sequence and structural information across antibody modeling and design. They also motivate future integration of generative modeling with representation-based candidate evaluation, while prospective experimental validation remains essential for establishing the extent to which computational improvements translate into molecular function.

\paragraph{Limitations and Future Directions.}
Several limitations define the scope of our conclusions. First, although the repertoire analysis establishes substantial complementarity between camelid VHHs and human HCAbs, the individual downstream contributions of corpus composition and sampling distribution have not been independently isolated. Second, the model-scale comparisons involve different continued-pretraining token budgets and therefore characterize the evaluated model families without establishing a controlled scaling law. Third, the retrospective reranking study examines candidate prioritization on held-out targets, with potential framework sharing across targets and without systematic off-target measurements. Finally, the generative evaluations rely on predicted structural confidence across a reference-selected set of 14 antigen clusters. These computational measurements provide a common basis for comparison, while experimental binding, specificity, and biophysical characterization remain necessary to establish the functional properties of newly generated sequences.

\paragraph{Conclusion.}
In this work, we examined how biological repertoire diversity, model specialization, and parameter scale shape the development of foundation models for single-domain antibodies. Across these investigations, three observations emerge. The biological origin of additional sequences influences the diversity available for learning. The benefits of domain specialization transfer broadly across model capacities. The relative utility of individual models depends on the biological endpoint and the form of generalization being evaluated.
Together, \corpus{}, \plm{}, \bench{}, and \genmodel{} provide a common foundation for studying these questions across antibody representation and computational design.
More broadly, our findings suggest that progress in antibody foundation modeling should be assessed along multiple dimensions, including the biological diversity represented in the data, the transferability of learned representations, and the breadth of experimental settings in which those representations remain informative.

\clearpage
\begingroup
\pdfbookmark[1]{References}{main-references}
\setlength{\bibsep}{3.5pt plus 1pt minus 1pt}
\urlstyle{same}
\providecommand{\doi}[1]{\href{https://doi.org/#1}{doi:\,\nolinkurl{#1}}}
\bibliographystyle{unsrtnat}
\bibliography{main}
\endgroup

\vspace{1em}
\section*{Contributions}
\pdfbookmark[1]{Contributions}{main-contributions}

\noindent\textbf{Main Contributor}\\[2pt]
Xinwu Ye

\medskip
\noindent\textbf{Project Lead}\\[2pt]
Yijingxiu Lu

\medskip
\noindent\textbf{Contributors}\\[2pt]
Benyu Zhou, Tongyu Wu, Yuanlong Feng, Yikai Wu, Yulin Zhang, Tengbo Zhang, Jiwei Zhang

\medskip
\noindent\textbf{Corresponding Author}\\[2pt]
He Cao

\medskip
\noindent\textbf{Academic Advisor}\\[2pt]
Shenghua Gao

\clearpage
\beginappendix
\setcounter{figure}{0}
\renewcommand{\thefigure}{S\arabic{figure}}
\renewcommand{\theHfigure}{S\arabic{figure}}
\setcounter{table}{0}
\renewcommand{\thetable}{S\arabic{table}}
\renewcommand{\theHtable}{S\arabic{table}}

\section{Pretraining Corpus Protocols and Single-Arm Repertoire Profiles}
\label{app:data_details}

This appendix provides the wet-lab immunization protocol, fine-grained curation parameters, statistical definitions, and single-arm repertoire profiles complementing \Cref{sec:data}.

\subsection{Immunization and Repertoire Sequencing Protocol}

Under the ImmuMab Heavy\textsuperscript{\textregistered} dual-modality protocol, humanized transgenic mice expressing fully human heavy-chain-only antibody variable domains (human IGHV, IGHD, and IGHJ without paired light chains) were immunized across two parallel arms. One arm used recombinant hFc-fusion protein (two cohorts of $n = 4$ each, total $n = 8$), and the other used target-encoding mRNA-LNP ($n = 8$). Both arms used stage-adapted adjuvants and a tapered prime--boost schedule on Days~0, 7, 14, and~28. Dosing comprised 60~$\mu\mathrm{g}$ prime and 30~$\mu\mathrm{g}$ maintenance boosts in the protein arm, versus 50~$\mu\mathrm{g}$ prime and 25~$\mu\mathrm{g}$ maintenance boosts in the mRNA-LNP arm. Titer-guided supplemental boosts were optional, followed by a titer-timed pre-harvest final boost of 60~$\mu\mathrm{g}$ and 50~$\mu\mathrm{g}$, respectively. Specific target identities, adjuvant recipes, and multi-route injection formulations are withheld for commercial confidentiality. Peripheral blood ($\sim$100~$\mu\mathrm{L}$ per mouse) was collected via submandibular venipuncture on Days~21 and~35. Samples were clarified by centrifugation ($12{,}000 \times g$, 5~min at room temperature), aliquoted ($\sim$10~$\mu\mathrm{L}$ per tube), and stored at $-20\,^\circ\mathrm{C}$ for quality control. Following the final pre-harvest boost, B~cells were harvested from spleen and secondary lymphoid tissues for total RNA extraction, targeted VH library preparation, and paired-end sequencing. The sequenced Human HCAb corpus maps 26 libraries to 10 humanized mice across 9 antigen campaigns. Because no mouse spanned multiple campaigns, antigen-specific and mouse-specific effects cannot be separated cleanly.

\subsection{Curation Parameters, Statistical Definitions, and Data Availability}

\paragraph{Numbering Thresholds and Metadata Priority.}
Where IMGT numbering was executed locally via ANARCI~\citep{dunbar2016anarci}, alignment used HMMER~3.3.2 with a domain bit-score threshold of 80 (supplementing upstream ANARCII~\citep{greenshieldswatson2026anarciu} numbering on public records). Every public record retained separate biological host species, germline reference species, and V/J resolution status fields. Library design followed a strict priority order: synthetic/engineered $>$ immunized $>$ na\"{\i}ve/pre-immune $>$ unspecified natural/antibody--antigen.

\paragraph{FR2 Motifs, Germline Stratification, and Cluster Sampling.}
Framework-2 hallmark tetrads concatenated IMGT positions 42, 49, 50, and 52 over complete unmasked domains ($f_m = N_m / N_{\mathrm{complete}}$). For public VHHs, we stratified amino-acid-based V and J reference matches by alignment reference panel $r$ ($f_{g \mid r} = N_{g,r} / N_r$ and $r_{4\text{-Cys}}(g) = N_{4\text{-Cys},g} / N_g$), because dedicated llama and Bactrian camel IMGT references are incomplete in upstream pipelines. Joint CDR3 clustering used MMseqs2 Linclust~\citep{steinegger2017mmseqs2,steinegger2018linclust} at 70\% and 90\% minimum sequence identity with 80\% bidirectional alignment coverage. Under cluster-aware sampling over $C$ surviving non-empty clusters with sizes $n_c$, each sequence $x \in c$ is drawn with probability
\begin{equation}
  P(x \in c) = \frac{w(n_c) / n_c}{\sum_{j=1}^{C} w(n_j)},
\end{equation}
recovering sequence-equal sampling for $w(n_c) = n_c$, uniform cluster sampling for $w(n_c) = 1$ (used for \plm{} pretraining), and tempered weighting for $w(n_c) = n_c^{\alpha}$.

\paragraph{CDR3 Diversity and Clonotype Definitions.}
We used the frozen 30~November~2026 release of 138,435,613 distinct mature domains (65,275,784 public VHHs and 73,159,829 Human HCAbs) for this sensitivity analysis, rather than the final filtered corpus of 138,363,681 domains. We retained the joint MMseqs2 Linclust assignments at 70\% and 90\% CDR3 amino-acid identity with 80\% bidirectional coverage. Exact matching required identical full-length CDR3 amino-acid sequences. Within each repertoire, we counted each domain once and defined a singleton as a group containing one domain. We held group assignments fixed and summed $1-\binom{N-k}{m}/\binom{N}{m}$ over groups of size $k$ to calculate the expected number of groups represented in a sample of $m$ domains drawn without replacement from $N$ domains.

We defined a sequence-based clonotype by an exact CDR3 amino-acid match and matching V and J assignments. For public VHHs, we used only gene names inferred from amino-acid alignments. Among the 65,135,709 domains with both assignments, requiring matching V and J gene names in addition to identical CDR3 sequences increased the number of groups from 16,708,044 to 20,054,589. We included the remaining 140,075 domains only in the CDR3-only analyses.

For Human HCAbs, we compared gene and allele criteria on the same 55,036,775 domains with nucleotide-supported V and J allele calls. We obtained gene names by removing allele suffixes. In a separate gene-level analysis, we recovered a missing V or J assignment only if all candidate alleles across the linked nucleotide records mapped to a single gene at that locus. This added 3,340,732 domains, yielding 15,616,143 groups among 58,377,507 domains. These clonotypes describe sequence redundancy in pooled repertoires, not cell counts or clonal ancestry.

\paragraph{Software Environment and Data Availability.}
Data curation and verification used Python~3.12, and statistical visualization used R~4.3.1 and Matplotlib. Public sequences remain available from their respective original repositories under upstream licenses, whereas the proprietary Human HCAb corpus is withheld for commercial confidentiality.

\begin{figure}[p]
  \centering
  \includegraphics[width=\textwidth,height=0.85\textheight,keepaspectratio]{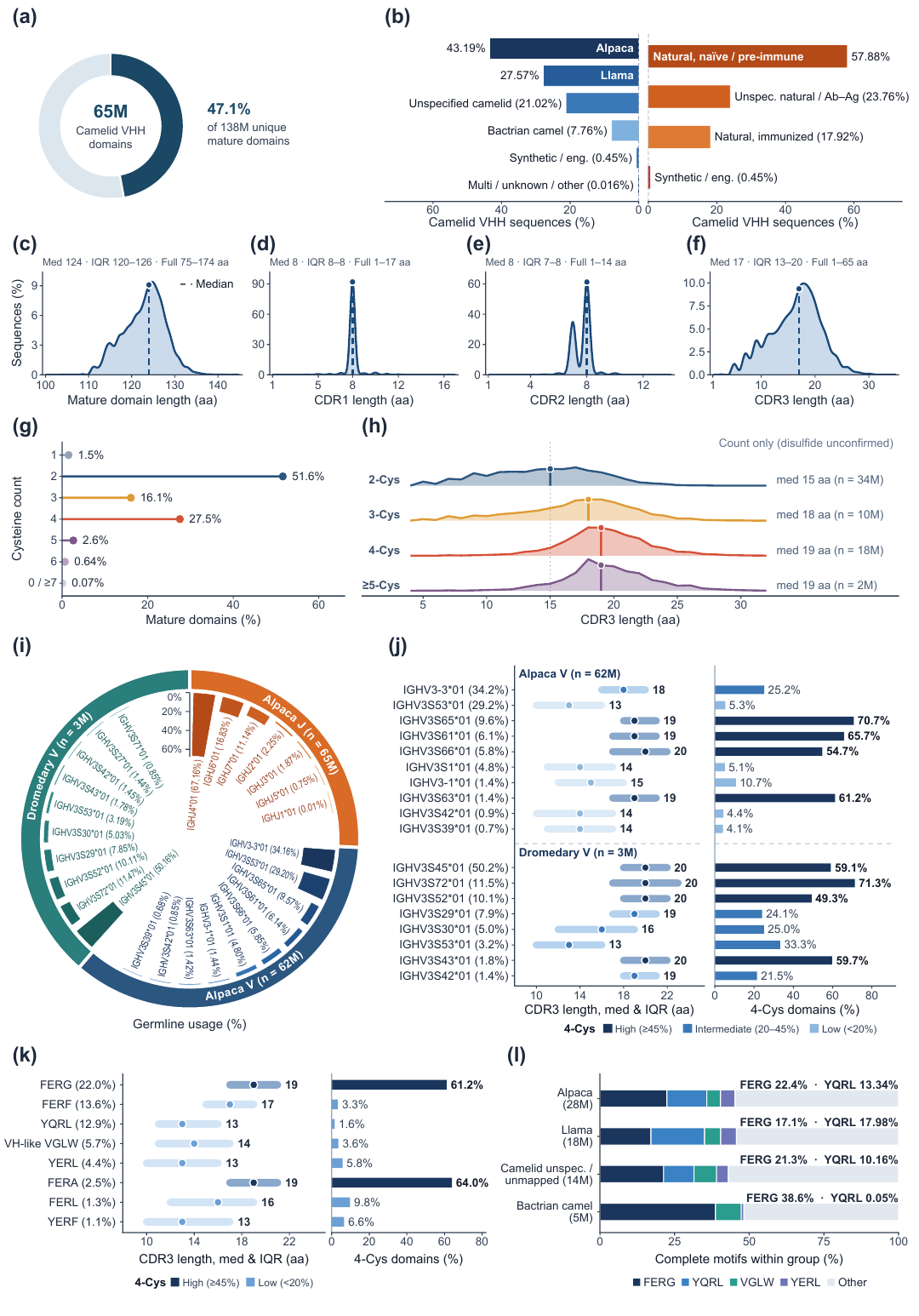}
  \caption{%
    \textbf{Composition, sequence architecture, germline usage, and FR2 motifs of the public Camelid VHH repertoire.}
    \textbf{(a)} Camelid VHH domains account for 47.1\% of the combined corpus (65M of 138M unique mature domains).
    \textbf{(b)} Host species (99.5\% camelid and 0.5\% synthetic, engineered, or other), library type, and immunization status.
    \textbf{(c--f)} Mature-domain and CDR1--3 length densities (dashed lines indicate medians).
    \textbf{(g,h)} Domain cysteine counts and CDR3 length ridgeline shift ($+4$~aa median from 2-Cys to 4-Cys).
    \textbf{(i,j)} Amino-acid-based V and J reference matches by alignment panel, with CDR3 length and 4-Cys prevalence for each reference label.
    \textbf{(k,l)} Top four-site FR2 hallmark motifs (IMGT 42, 49, 50, 52) and cross-species motif composition.%
  }
  \label{fig:public_vhh_corpus}
\end{figure}

\begin{figure}[p]
  \centering
  \includegraphics[width=\textwidth,height=0.85\textheight,keepaspectratio]{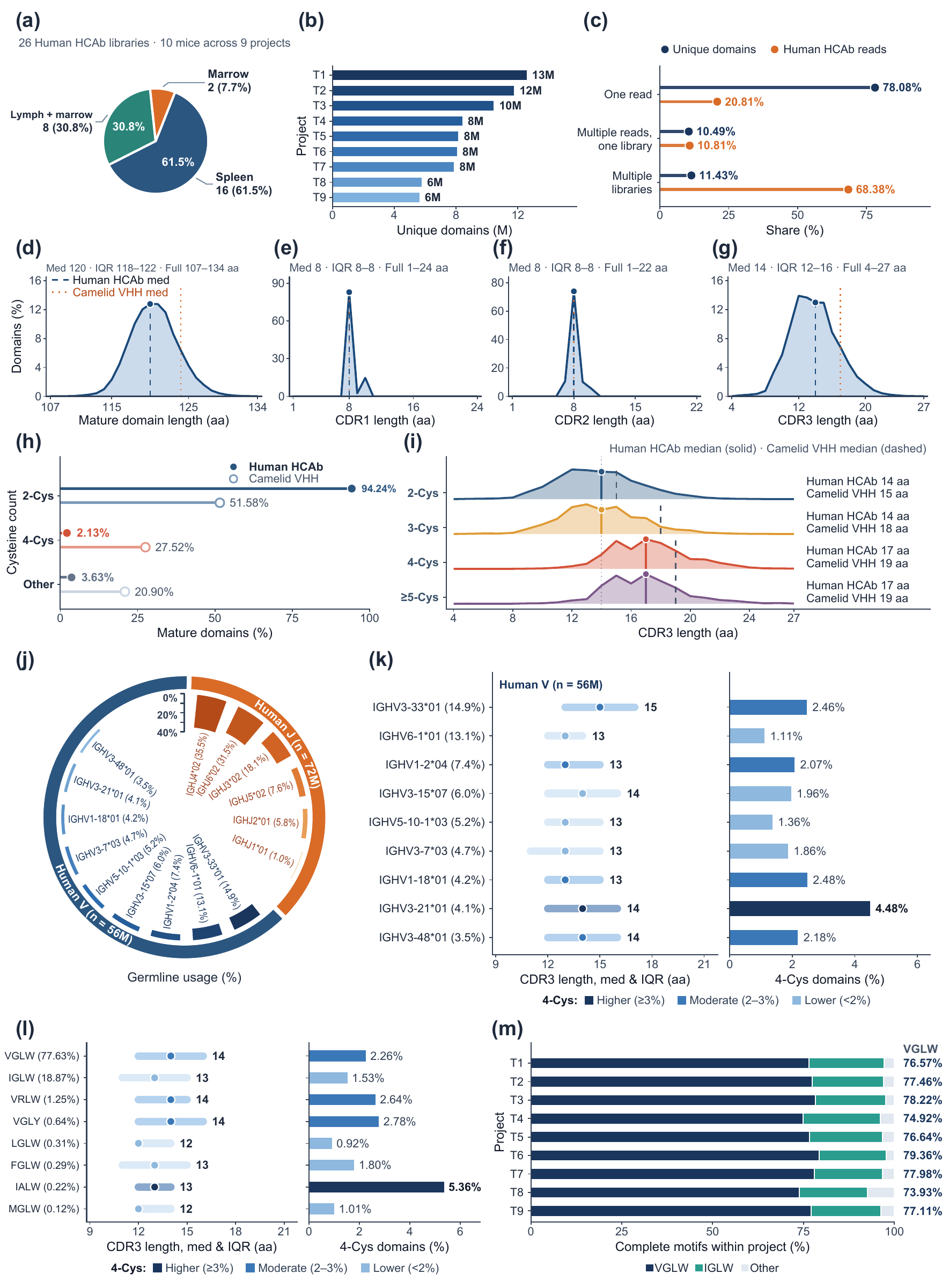}
  \caption{%
    \textbf{Human HCAb repertoire characteristics and comparison with Camelid VHHs (73M unique Human HCAb domains).}
    \textbf{(a--c)} Tissue distribution across 26 libraries, distinct domains per campaign (T1--T9), and the shares of unique domains and reads by level of support.
    \textbf{(d--g)} Mature-domain and CDR1--3 length distributions with Human HCAb (blue dashed) and Camelid VHH (orange dotted) medians.
    \textbf{(h,i)} Cysteine count profiles and CDR3 length shifts across 2, 3, 4, and $\ge 5$ cysteines.
    \textbf{(j,k)} Top human IGHV and IGHJ unambiguous germline calls with per-allele CDR3 length and 4-Cys frequency.
    \textbf{(l,m)} Top four-site FR2 motifs (VGLW/IGLW totaling 96.5\%) and per-campaign stability across T1--T9.%
  }
  \label{fig:private_hcab_v21}
\end{figure}

\begin{figure}[p]
  \centering
  \includegraphics[width=\textwidth,height=0.74\textheight,keepaspectratio]{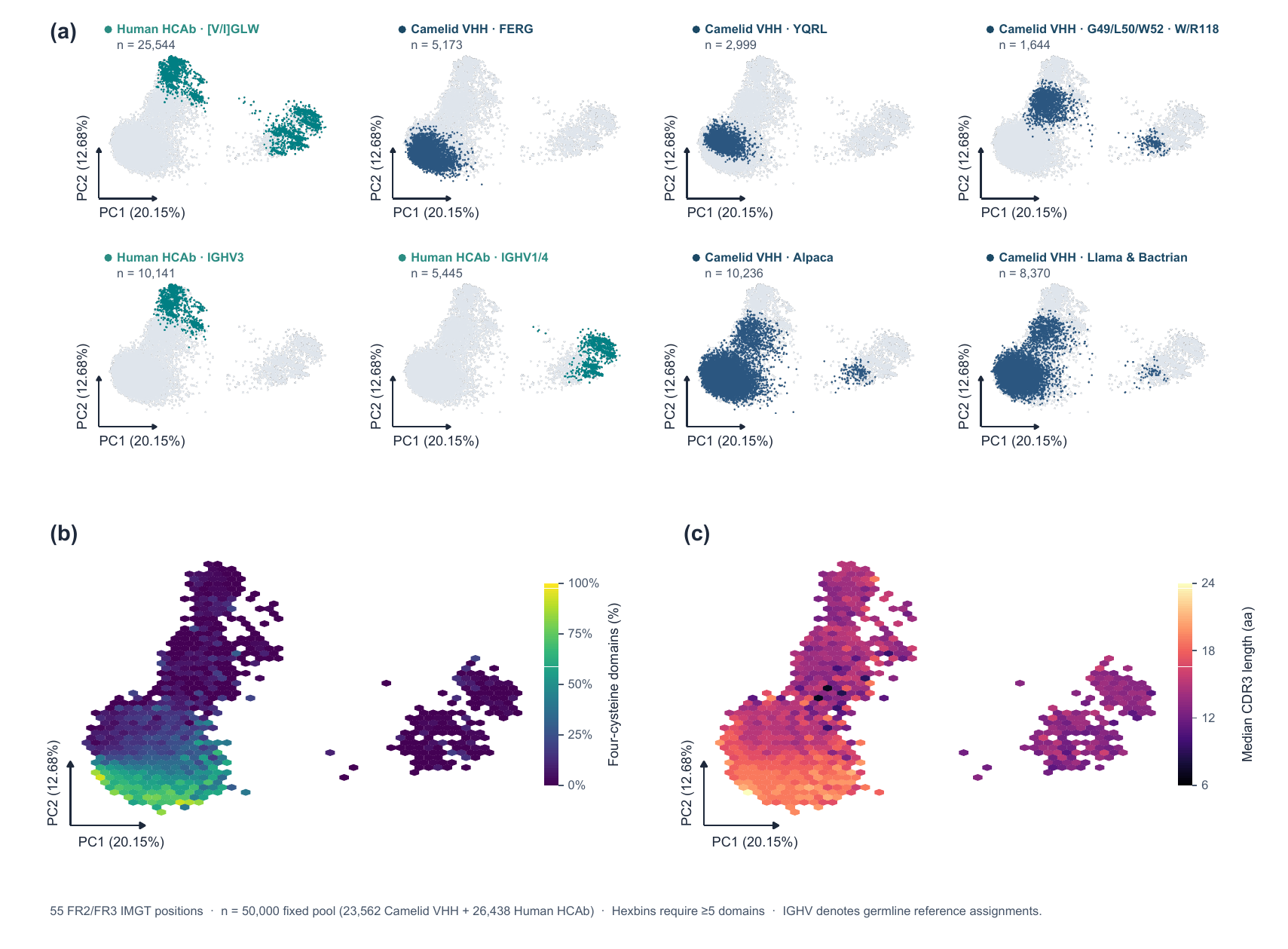}
  \caption{%
    \textbf{Principal component landscape of FR2 and FR3 framework sequence space.}
    PCA over 55 FR2 and FR3 IMGT positions across a balanced 50,000-domain subsample (23,562 Camelid VHH and 26,438 Human HCAb, with PC1 explaining 20.15\% and PC2 explaining 12.68\% of variance).
    \textbf{(a)} Subpopulation projections highlighting Human HCAb [V/I]GLW, IGHV3, and IGHV1/4 subsets alongside Camelid VHH FERG, YQRL, VH-like G49/L50/W52, and camelid species-group subsets.
    \textbf{(b--c)} Hexbin maps ($\ge 5$ domains per bin) showing local 4-Cys prevalence \textbf{(b)} and median CDR3 length \textbf{(c)}.%
  }
  \label{fig:supp_pca_space}
\end{figure}

\begin{figure}[p]
\centering
\begin{minipage}{0.90\linewidth}
  \input{figures/Figure_S4.tex}
\end{minipage}
\caption{\textbf{CDR3 diversity and the effect of V/J assignments on sequence grouping.}
The analysis uses the frozen release before the final public-source filter.
\textbf{(a,b)} Number of CDR3 groups and percentage containing one distinct domain within each repertoire. The 70\% and 90\% thresholds use joint clusters; 100\% denotes identical CDR3 amino-acid sequences.
\textbf{(c)} Percentage of domains in each group-size range.
\textbf{(d)} Expected group counts in samples of distinct mature domains drawn without replacement. Labels mark 60~million domains.
\textbf{(e)} Each shaded block compares grouping rules on the same domains. Public V/J genes were inferred from amino-acid sequences. Human HCAb assignments were supported by nucleotide annotations. The unshaded row includes additional domains resolved at the gene level.}
\label{fig:cdr3_sensitivity}
\end{figure}

\clearpage
\section{Model Training Hyperparameters and Implementation Details}
\label{app:training_details}

This appendix summarizes the optimization hyperparameters, mixed-precision configurations, and validation schedules used for \plm{} and \genmodel{} (\Cref{sec:models}).

\paragraph{\plm{} Continued Pretraining.}
All three single-sequence \plm{} scales optimize masked language modeling with AdamW ($\beta_1 = 0.9$, $\beta_2 = 0.95$, $\epsilon = 10^{-8}$, weight decay $0.01$, and gradient norm clipping at $1.0$). Learning rate follows a 1,000-step linear warmup to a constant peak of $4.6 \times 10^{-4}$. Dynamic length-bucketed batching enforces fixed per-step budgets of effective amino-acid tokens (excluding special tokens and padding). \plm-300M trains for 4,000 steps (20.48B tokens total) and \plm-600M trains for 2,000 steps (10.24B tokens total), both in BF16 mixed precision with FP32 master weights and optimizer states at 5.12M effective AA tokens per step. \plm-6B trains for 2,000 steps with FP8 mixed-precision linear layers, BF16 attention, and FP32 master weights and optimizer states at 2.88M effective AA tokens per step (5.76B tokens total). For \plm-RAR-600M, training initializes from \plm-600M with fresh AdamW state and trains on 18.72B effective query AA tokens (1.44M query AA tokens per step, excluding reference tokens and padding) in BF16 mixed precision with FP32 master weights and optimizer states, using a 1,000-step linear warmup to constant peak learning rates of $1 \times 10^{-4}$ for the shared backbone and $4.6 \times 10^{-4}$ for the three fusion blocks (layers 12, 24, and 36, SwiGLU inner width 3,072). Static retrieval indexes all 138,435,613 sequences in \corpus{} with a frozen copy of \plm-600M (IVF 131,072 lists, HNSW routing with $\mathrm{ef}=128$, $\mathrm{nprobe}=128$, depth 4,096, exact cosine rescoring) to form a 16-neighbor pool per query excluding exact matches, applying 20\% reference-group dropout and sampling up to four distinct references during training.

\paragraph{\genmodel{} Stage~2 Training and Validation Schedule.}
All four \genmodel{} Antigen Conditioner tiers (R8, R16, R32, and R48) share identical Stage~2 optimization settings: AdamW ($\beta_1 = 0.9$, $\beta_2 = 0.98$, $\epsilon = 10^{-8}$, weight decay $0$, and gradient norm clipping at $1.0$), a 1,000-step linear warmup to a constant learning rate of $5 \times 10^{-4}$, and 20,000 total updates in BF16 mixed precision with FP32 master weights and optimizer states. Dynamic token batching maintains global budgets of 108,000 tokens per step for R8, 56,000 for R16 and R32, and 32,000 for R48. Full validation loss across all 1,097 held-out pairs is evaluated at step~0, every 100 steps through step~1,000, and every 1,000 steps through step~20,000 to select the minimum-loss checkpoint for each scale. Supplementary Table~\ref{tab:app_training_hparams} summarizes these training configurations.

\begin{table}[!htbp]
  \centering
  \caption{\textbf{Training hyperparameters for \plm{} continued pretraining and \genmodel{} Stage~2 joint training.} Token budgets report the global number of tokens processed per optimizer update.}
  \label{tab:app_training_hparams}
  \scriptsize
  \setlength{\tabcolsep}{4.5pt}
  \resizebox{\textwidth}{!}{%
  \begin{tabular}{@{}l c c c c@{}}
    \toprule
    \textbf{Setting} & \textbf{\plm-300M / 600M} & \textbf{\plm-6B} & \textbf{\plm-RAR-600M} & \textbf{\genmodel{} (Stage~2, R8--R48)} \\
    \midrule
    Training objective & MLM (Random 15\% default) & MLM (Random 15\%) & Retrieval MLM (query 15\%) & Causal LM on VHH tokens \\
    Optimizer & AdamW ($\beta_1=0.9$, $\beta_2=0.95$) & AdamW ($\beta_1=0.9$, $\beta_2=0.95$) & AdamW ($\beta_1=0.9$, $\beta_2=0.95$) & AdamW ($\beta_1=0.9$, $\beta_2=0.98$) \\
    $\epsilon$ / Weight decay / Grad clip & $10^{-8}$ / $0.01$ / $1.0$ & $10^{-8}$ / $0.01$ / $1.0$ & $10^{-8}$ / $0.01$ / $1.0$ & $10^{-8}$ / $0$ / $1.0$ \\
    Learning rate schedule & 1k warmup, $4.6 \times 10^{-4}$ const. & 1k warmup, $4.6 \times 10^{-4}$ const. & 1k warmup, $10^{-4}$ (backbone) / $4.6 \times 10^{-4}$ (fusion) & 1k warmup, $5 \times 10^{-4}$ const. \\
    Global token budget / step & 5.12M effective AA & 2.88M effective AA & 1.44M query AA ($\le 4$ refs) & 108k (R8), 56k (R16/R32), 32k (R48) \\
    Numerical precision & BF16 + FP32 master/opt. & FP8 linear, BF16 attn, FP32 master/opt. & BF16 + FP32 master/opt. & BF16 + FP32 master/opt. \\
    Training budget & 20.48B (300M) / 10.24B (600M) AA & 5.76B AA & 18.72B query AA & 20k steps (best val: 700 / 2k / 4k / 7k) \\
    \bottomrule
  \end{tabular}}
\end{table}

\clearpage
\section{\bench{} Curation, Audit Details, and Evaluation Protocols}
\label{app:eval_protocols}

\subsection{NbBench Leakage Audit and Supervised Training Protocol}

Across the eleven public nanobody classification, regression, and residue-level tasks (33 train/validation/test splits totaling 874,786 raw records) adopted from NbBench~\citep{zhang2025nbbench}, exact sequence deduplication followed a strict Test $>$ Validation $>$ Train retention hierarchy:
\begin{itemize}
  \item \textbf{CDRInf / VRCls / NbType:} we removed 5 malformed test records (invalid entries or inverted CDR spans) and all cross-split exact sequence or masked-input duplicates, including 23.3\% of original CDRInf test records (664/2,847) that shared exact inputs and targets with training or validation splits. We also corrected NbType's reference 7-class output layer to its 5 actual classes. Final training, validation, and test counts are 12,066 / 3,248 / 2,842 (CDRInf), 13,197 / 3,268 / 2,842 (VRCls), and 10,668 / 1,808 / 3,089 (NbType).
  \item \textbf{SARS-2 / hIL6 / PolyRx:} we removed all 141 contradictory-label input groups (419 records: 88 in SARS-2, 305 in hIL6, and 26 in PolyRx) and collapsed 5,000 identical-label duplicates (395, 4,602, and 3, respectively).
  \item \textbf{Affinity-seq / Affinity-score:} we removed three cross-split duplicate entries, leaving 12,734 unique records. Affinity-seq training and validation splits were re-partitioned strictly by sequence cluster (8,887 / 1,302 / 2,545), while Affinity-score preserved score-stratified splits (8,913 / 1,273 / 2,548).
  \item \textbf{Paratope:} we eliminated all 24 VHH sequences shared between original training and test splits (leaving 710 / 135 / 240 records). Binary contact scoring was corrected from $\sigma(z_1)$ to $\sigma(z_1 - z_0)$ and averaged equally across complexes.
\end{itemize}
All supervised heads train on frozen full-precision (FP32) encoders for up to 100 epochs with batch size 32, per-epoch validation, 20-epoch early stopping, and three random seeds (42--44). For \plm-RAR-600M, every evaluation query (after task masking when applicable) is encoded with the frozen \plm-600M retriever to select up to four distinct references from \corpus{}, excluding exact matches and equal-length references matching all visible query residues, and downstream heads consume the resulting final-layer fused query representations.

\subsection{Linear Probe and \emph{De Novo} Reranking Specifications}

For External $T_m$, VHH Yield, PSR, and the five Humanization endpoints, final-layer valid-residue mean-pooled embeddings are standardized on training folds only. Models fit Ridge regression ($\alpha \in \{10^{-3}, \dots, 10^{5}\}$) or L2-regularized logistic regression ($C \in \{10^{-3}, \dots, 10^{3}\}$), with hyperparameters tuned over nested family- or source-isolated inner folds. For \emph{de novo} binder reranking~\citep{benchbench2026}, we adopt the 2,445 unique SPR-measured designs (115--130~aa across 15 frameworks, comprising 178 binders and 2,267 experimentally measured nonbinders) produced by six design methods (BindCraft2, BoltzGen, ESMFold2, Germinal, mBER, and Promera~2) across 17 targets, excluding the 408 off-protocol RFD4-Proteina records omitted from the original study's main comparison. Every target contributes 144 designs except DLL4 (141 designs), and evaluation uses 17-fold leave-one-target-out cross-validation so each fold trains on 16 targets (2,301 or 2,304 VHHs) and predicts out-of-fold scores for the held-out target. Within each training fold, frozen final-layer mean-pooled VHH embeddings $\mathbf{x}$ (averaged over all training sequences) and shared frozen ESM-C 600M antigen construct embeddings $\mathbf{a}$ (counted once per training target) are standardized per dimension (population SD floor $10^{-5}$) and clipped to $[-6, 6]$. Candidates are scored via $z = \boldsymbol{\beta}^{\top}\tanh(W^{\top}\mathbf{x}) + \boldsymbol{\gamma}^{\top}\mathbf{a} + b$ ($W \in \mathbb{R}^{d \times 32}$, zero-mean Gaussian initialization with variance $1/d_{\text{in}}$, zero intercept), trained from scratch for a fixed 32 full-batch AdamW steps (learning rate $10^{-3}$, weight decay $0.01$, and class-balanced binary cross-entropy, with no validation early stopping) across three random seeds (42--44, totaling 51 heads per model). While the antigen term $\boldsymbol{\gamma}^{\top}\mathbf{a}$ contributes to joint cross-target training, it acts as a constant offset within a fixed held-out target at inference. Non-interpolated average precision is computed separately per held-out target without pooling scores across targets, averaged equally ($1/17$ weight) per seed, and then averaged across seeds. In paired target-level bootstrap comparisons against matched ESM-C backbones (50,000 resamples), \plm-6B improves by $+0.0788$ (14/17 targets, 95\% CI $[+0.0285, +0.1455]$) and \plm-600M improves by $+0.0202$ (10/17 targets, 95\% CI $[-0.0091, +0.0500]$), while \plm-RAR-600M reaches 0.2130 ($+0.0265$ over \plm-600M across 10/17 targets). Because training and test targets can share frameworks and candidates were not profiled against off-target antigens, this protocol evaluates target-isolated retrospective prioritization rather than antigen specificity.

\subsection{VHH Nativeness and Humanization Assessment}
\label{app:nativeness}

As described in \Cref{sec:benchmark}, the five Humanization tasks in \bench{} evaluate each experimental endpoint separately (binding affinity $K_d$, binding potency $\mathrm{EC}_{50}$, melting temperature $T_m$, size-exclusion chromatography monomer purity, and expression yield) using source-macro Spearman's $\rho$ within matched assay strata under nested leave-one-source-out cross-validation. Alongside these quantitative experimental readouts, sequence-level tools such as AbNatiV~\citep{ramon2024abnativ} assess humanness ($H$) and VHH nativeness ($N$) using separate models of human VH and camelid VHH repertoires, respectively. For a humanized variant $v$ with a uniquely identified parental sequence $p$, paired sequence-level comparisons measure score shifts $\Delta H = H(v) - H(p)$ and $\Delta N = N(v) - N(p)$, where increasing humanness ($\Delta H > 0$) can coincide with reduced VHH nativeness ($\Delta N < 0$). Neither sequence-level nativeness scores nor the five experimental endpoints directly measure clinical immunogenicity.

\subsection{Excluded Saturated Classification Tasks}
\label{app:saturated}

As noted in \Cref{sec:benchmark}, two cleaned classification tasks saturate at 0.976--0.999 Macro-F1 across virtually every encoder. These are variable-region token classification (VRCls, 4-class Macro-F1 across FR and CDR1--3 on 2,842 test sequences) and single-domain type classification (NbType, 5-class Macro-F1 on 3,089 test sequences after correcting the reference 7-class output layer to 5 classes). To avoid diluting multi-task rankings with near-ceiling variance, we exclude both tasks from \bench{} and omit them from subsequent model evaluations. Supplementary Table~\ref{tab:app_saturated} documents this ceiling effect across representative encoders.

\begin{table}[!htbp]
  \centering
  \caption{\textbf{Saturation analysis on excluded NbBench~\citep{zhang2025nbbench} classification tasks (VRCls and NbType tracks, measured in Macro-F1 $\uparrow$).} Values report 3-seed mean (sample SD, seeds 42--44) on cleaned splits. Best per column is \best{bold}, and second best is \second{underlined}.}
  \label{tab:app_saturated}
  \small
  \setlength{\tabcolsep}{10pt}
  \begin{tabular}{@{}l cc@{}}
    \toprule
    \textbf{Model} & \textbf{VRCls (Macro-F1 $\uparrow$)} & \textbf{NbType (Macro-F1 $\uparrow$)} \\
    \midrule
    \multicolumn{3}{l}{\textit{General Protein Language Models}} \\
    ProtBert & 0.9980 {\tiny(0.0001)} & 0.9947 {\tiny(0.0017)} \\
    ESM-2 150M & \best{0.9990} {\tiny(0.0000)} & 0.9858 {\tiny(0.0015)} \\
    ESM-2 650M & \second{0.9989} {\tiny(0.0001)} & 0.9941 {\tiny(0.0036)} \\
    ESM-C 300M & 0.9983 {\tiny(0.0000)} & 0.9969 {\tiny(0.0000)} \\
    ESM-C 600M & 0.9987 {\tiny(0.0000)} & 0.9971 {\tiny(0.0002)} \\
    ESM-C 6B & 0.9986 {\tiny(0.0002)} & 0.9950 {\tiny(0.0005)} \\
    \midrule
    \multicolumn{3}{l}{\textit{Antibody Language Models}} \\
    AbLang-H & 0.9955 {\tiny(0.0000)} & \second{0.9981} {\tiny(0.0010)} \\
    AbLang-L & 0.9944 {\tiny(0.0001)} & 0.9909 {\tiny(0.0049)} \\
    AntiBERTy & 0.9965 {\tiny(0.0002)} & 0.9979 {\tiny(0.0021)} \\
    AntiBERTa2 & 0.9980 {\tiny(0.0000)} & 0.9905 {\tiny(0.0050)} \\
    AntiBERTa2-CSSP & 0.9972 {\tiny(0.0000)} & 0.9970 {\tiny(0.0003)} \\
    IgBert & 0.9969 {\tiny(0.0001)} & \best{0.9988} {\tiny(0.0002)} \\
    \midrule
    \multicolumn{3}{l}{\textit{Nanobody Language Models}} \\
    NanoBERT & 0.9914 {\tiny(0.0000)} & 0.9847 {\tiny(0.0020)} \\
    VHHBERT & 0.9845 {\tiny(0.0001)} & 0.9759 {\tiny(0.0024)} \\
    \midrule
    \multicolumn{3}{l}{\textit{Ours (\plm{})}} \\
    \plm-600M & 0.9948 {\tiny(0.0000)} & 0.9959 {\tiny(0.0000)} \\
    \plm-6B & 0.9962 {\tiny(0.0001)} & 0.9910 {\tiny(0.0020)} \\
    \bottomrule
  \end{tabular}
\end{table}

\section{Generative Baseline Conditioning Protocol}
\label{app:gen_baselines}

All seven 3D generative baselines in \Cref{tab:gen_main} were evaluated under a shared blind IMGT CDR1--3 design protocol across the 124 held-out test pairs. For each pair, the 3D antigen structure and the target VHH framework coordinates (IMGT FR1--FR4) were extracted from the AlphaFold~3 reference complex. To prevent reference leakage, native CDR1--3 sequences, coordinates, and loop lengths were completely removed and replaced with synthetic glycine placeholders drawn from a shared public loop-length prior (H1: 8 residues, H2: 8 residues, and H3: 7--15 residues). No epitope or hotspot annotations were provided to any baseline. To eliminate the source antibody--antigen relative pose, the antigen and framework structures were independently recentered and subjected to deterministic 3D rotations.

Each baseline generated $K = 8$ candidates per test pair with official unmodified checkpoints, and all accepted designs were verified to preserve the exact input antigen sequence, the four IMGT framework segments, and the shared CDR length prior:
\begin{itemize}
  \item \textbf{RFantibody:} generated 2 diffusion backbones (50 diffusion steps, no hotspots) paired with 4 ProteinMPNN CDR1--3 sequences per backbone (temperature 0.2, cysteine omitted) conditioned on the 3D antigen and 3D framework structures.
  \item \textbf{BoltzGen:} executed the nanobody design and inverse-folding protocol (500 sampling steps, inverse-folding temperature 0.1) for 2 backbones and 4 sequences per backbone conditioned on the 3D antigen and 3D framework structures, with CDR1--3 masked for design and no binding-site annotations.
  \item \textbf{RFD4-Proteina:} generated 8 replicates conditioned on separate rigid backbone groups for the 3D antigen and fixed IMGT framework while jointly designing CDR1--3 sequence and coordinates without epitope hotspots.
  \item \textbf{IgGM:} ran 8 independent seeds (10 steps, temperature 1.0, without relaxation) conditioned on the 3D antigen structure, masked VHH framework sequence (without framework coordinates), and an all-zero epitope tensor.
  \item \textbf{DiffAb:} sampled 8 independent seeds using the multi-CDR sequence--structure co-design checkpoint (100 steps, heavy chain only) on the independently transformed 3D antigen and 3D framework structures via its native local anchor patch.
  \item \textbf{AbX:} generated 8 heavy-only CDR co-design samples (100 steps) on the independently transformed 3D antigen and 3D framework structures using its native 16\,\AA{} anchor patch and explicit IMGT region masks.
  \item \textbf{RFdiffusion:} generated 2 diffusion backbones (50 steps, complex checkpoint) with fixed antigen and IMGT framework motifs inpainting CDR1--3, followed by 4 ProteinMPNN CDR sequences per backbone (temperature 0.2, cysteine omitted).
\end{itemize}

\end{document}